\documentclass{article}

\usepackage{iclr2027_conference,times}

\usepackage{amsmath,amsfonts,bm}

\def\eqref#1{equation~\ref{#1}}

\def\1{\bm{1}}

\DeclareMathAlphabet{\mathsfit}{\encodingdefault}{\sfdefault}{m}{sl}
\SetMathAlphabet{\mathsfit}{bold}{\encodingdefault}{\sfdefault}{bx}{n}

\usepackage{hyperref}
\usepackage{url}
\usepackage{graphicx}
\usepackage{array}
\usepackage{booktabs}
\usepackage{multirow}
\usepackage{placeins}
\usepackage{wrapfig}
\usepackage{xspace}
\usepackage{tcolorbox}
\usepackage{enumitem}
\usepackage{tabularx} 
\usepackage{colortbl} 

\newcommand{\model}{Audio-Compass\xspace}
\newcommand{\dataset}{Compass-105k\xspace}

\title{\model: \\
Reference-free Component-wise Evaluator for Audio--Text Semantic Alignment
\vspace{-5pt}
}

\iclrpreprintcopy

\author{
Juseong Lee, Woongvi Park, Hwaran Lee%
\thanks{Corresponding author.} \\
Sogang University \\
\texttt{\{triever7, woongy, hwaranlee\}@sogang.ac.kr}
}

\begin{document}
\setcounter{footnote}{1} 

\maketitle
\vspace{\dimexpr-0.8cm+5pt\relax}
\setlength{\parskip}{0.4pc}
\begin{abstract}
Existing audio--text evaluation metrics tend to emphasize what sounds occur, while insufficiently assessing how they sound and how they relate over time.
We introduce \textbf{\model}, a 30B reference-free audio judge that produces overall and component-wise scores for sound events, sources, acoustic attributes, and temporal relations, along with structured rationales of matched, missing, and incorrect information.
To train \model, we construct \textbf{\dataset} with 105k fine-grained caption evaluations over 17.5k audio clips.
Our perception--reasoning cascade consolidates descriptions from selected audio-language models into high-quality synthetic references, against which GPT-5-mini evaluates candidate captions to generate scores and explanations as training targets.
Fine-tuned on this supervision, Audio-Compass evaluates audio--text alignment directly without references at inference time.
We evaluate Audio-Compass across BRACE, RELATE, PAM, and our newly introduced \textbf{Compass-Hallucination} benchmark for component-wise error detection. Audio-Compass achieves the highest pairwise accuracies for acoustic attributes (81.25\%), temporal relations (79.93\%), and macro-average accuracy (87.27\%) on Compass-Hallucination among the reference-free evaluation methods. 
Experiments with continuous scoring heads demonstrate that our supervision supports competitive component-wise evaluation without autoregressive decoding, providing a promising foundation for fine-grained reward modeling. 
By making previously overlooked semantic errors both identifiable and consequential, Audio-Compass enables more comprehensive and interpretable audio–text evaluation.
\end{abstract}
\suppressfloats[t]

\section{Introduction}
Audio--text semantic alignment underlies audio captioning, understanding, reasoning, and generation~\citep{kim2019audiocaps,drossos2020clotho,gong2024ltu,chu2023qwen,ghosh2024gama,ghosh2025af3,liu2024audioldm2,majumder2024tango2}. Despite advances in large audio language models (LALMs) and omni-modal models~\citep{ghosh2026afnext,yang2026moss,xu2025qwen3,Deepmind2025gemini3flash}, acoustic attributes and temporal relations remain harder to assess than sound event entities~\citep{wang2024x}. Existing metrics are also less sensitive to these errors (Table~\ref{tab:compass_hallucination_main}), motivating a component-wise approach to better assess these semantic dimensions.

Lexical metrics such as BLEU and CIDEr measure reference-caption overlap~\citep{papineni2002bleu,vedantam2015cider}, while CLAPScore directly measures audio--text similarity but struggles with fine-grained semantics~\citep{xiao2024reference,ghosh2024compa}. LALM judges and CAF-Score improve agreement with holistic human judgments~\citep{guo2025brace,lee2026cafscore}, without necessarily capturing component-specific errors. X-ACE provides component-wise assessment but requires reference captions~\citep{wang2024x}, which are costly and generally unavailable for generated audio. Further related work appears in Appendix A.

We introduce \textbf{\model}, a 30B reference-free evaluator producing overall and component-wise scores for sound events, sources, acoustic attributes, and temporal relations, with structured \textit{matched}, \textit{missing}, and \textit{incorrect} rationales. We train it on \textbf{\dataset}: 105k fine-grained caption evaluations over 17.5k audio clips. Our perception--reasoning cascade consolidates captions from selected LALMs into high-quality synthetic references, filters them using CLAP, and uses GPT-5-mini~\citep{singh2025openai} to generate scores and rationales. These references support training-data construction only; the Qwen3-Omni-based evaluator uses audio and a candidate caption directly at inference. {We further train continuous scoring heads on the same teacher scores to investigate direct component-wise scoring without autoregressive decoding.}

Our \textbf{Compass-Hallucination} benchmark measures component-specific error sensitivity.
\model{} outperforms all evaluated reference-free baselines in acoustic attribute accuracy (81.25\%), temporal relation accuracy (79.93\%), and macro-average accuracy (87.27\%) with score smoothing using FLEUR~\citep{lee2024fleur}.
Evaluation on BRACE, RELATE, and PAM~\citep{guo2025brace,kanamori25_interspeech,deshmukh2024pam} also demonstrates competitive agreement with human judgments, particularly on PAM, where \model{} achieves a Spearman correlation of 0.636, surpassing all evaluated baselines.

Continuous scoring heads further demonstrate the benefits of component-wise evaluation without autoregressive decoding (Section~\ref{sec:axis_wise_scores}). 
The LoRA head's Temporal Relation score achieves an SRCC of 0.487 on RELATE(OS), outperforming both its overall score and CAF-Score (0.436 each) without metric mixing. 
Combining Temporal Relation with M2D-CLAP improves the correlation to 0.521, while combining Sound Event with Human-CLAP achieves 0.492 on RELATE(IS), yielding the highest correlations among evaluated methods on the respective tasks. 
These results highlight the utility of our component-wise supervision for task-specific numerical scoring and suggest its potential for fine-grained reward modeling.
\section{Learning from High-Quality Synthetic Supervision}
\label{sec:methodology}
Inspired by prior findings that textual perceptual representations facilitate multimodal reasoning~\citep{Weng2025CaptionTR,ma2026omni}, we construct \dataset{} through a perception--reasoning cascade that decouples audio perception from evaluation. The pipeline converts audio into rich textual references, uses a text reasoning model to generate fine-grained evaluation supervision, and distills this supervision into a reference-free audio judge.

\begin{figure}[!t]
    \centering
    \includegraphics[width=\linewidth]{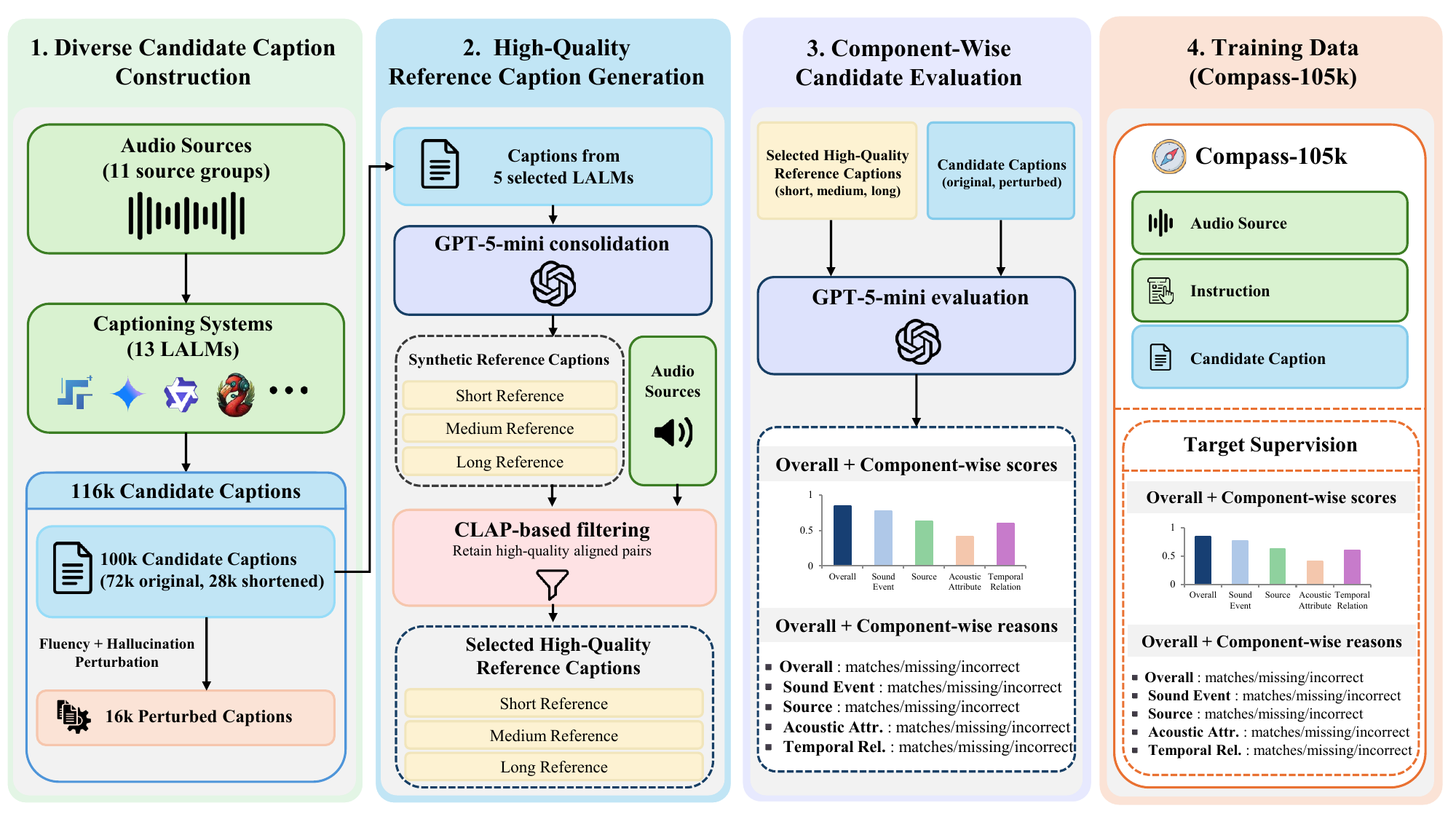}
    \caption{\dataset construction pipeline : We collect diverse candidate captions, consolidate selected LALM outputs into synthetic references, and use GPT-5-mini to generate component-wise evaluation supervision. The resulting audio--caption pairs and supervision are used to train the reference-free judge.}
    \label{fig:data_construction}
\end{figure}

\subsection{\dataset{}: Component-wise Supervision Construction}

\paragraph{Diverse Audio--text Pool Construction.}
We collect audio from 11 source groups, including AudioCaps~\citep{kim2019audiocaps} and Clotho-v2~\citep{drossos2020clotho}, and candidate captions from 13 systems with varying perceptual capabilities, including Qwen3-Omni~\citep{xu2025qwen3} and Audio Flamingo 3~\citep{ghosh2025af3}.
To mitigate reliance on caption length and diversify caption quality, we generate shortened variants from five systems while preserving key semantics, and also apply hallucination injection and fluency perturbations.
Audio sources, captioning systems, and construction prompts are detailed in Appendices~\ref{sec:appendix_audio_sources}, \ref{sec:appendix_lalms}, and~\ref{sec:appendix_construction}, respectively.

\paragraph{Synthetic High-Quality Reference Caption Generation.}
To address missing or sparse human references, we use GPT-5-mini~\citep{singh2025openai} to consolidate captions from five LALMs selected based on MMAU performance~\citep{sakshi2025mmau} into short, medium, and long synthetic references.
Using the minimum CLAPScore across reference variants, we remove the lowest-scoring 20\% within each source group, retaining 19.5k of 24k audios.
The consolidation prompt is provided in Appendix~\ref{sec:appendix_construction}.

\paragraph{Component-wise Candidate Evaluation.}
GPT-5-mini evaluates each candidate against the synthetic references, generating scores and structured rationales (\textit{Matched}, \textit{Missing}, and \textit{Incorrect}) for four semantic components---sound event, source, acoustic attribute, and temporal relation---and overall alignment.
Detailed evaluation criteria are provided in Figure~\ref{fig:candidate_caption_evaluation}.

\paragraph{Human Validation of Synthetic Supervision.}
Three annotators per sample audit 100 audios. By majority judgment, 96\% of synthetic references are accurate, 93\% complete, and 90\% satisfy both; rationale validity ranges from 83\% to 95\% across axes.
Teacher scores correlate with human mean scores at $\rho=0.672$, versus $0.358$--$0.424$ for CLAP-based and CAF-Score baselines.
Synthetic references win 75.4\% of non-tied comparisons against their constituent models. Appendix~\ref{sec:appendix_human_validation} gives protocols, axis-wise results, and error analysis.

\begin{figure}[!t]
    \centering
    \begin{minipage}[t]{0.49\linewidth}
        \centering
        \includegraphics[width=\linewidth,trim=24bp 3bp 151bp 4bp,clip]{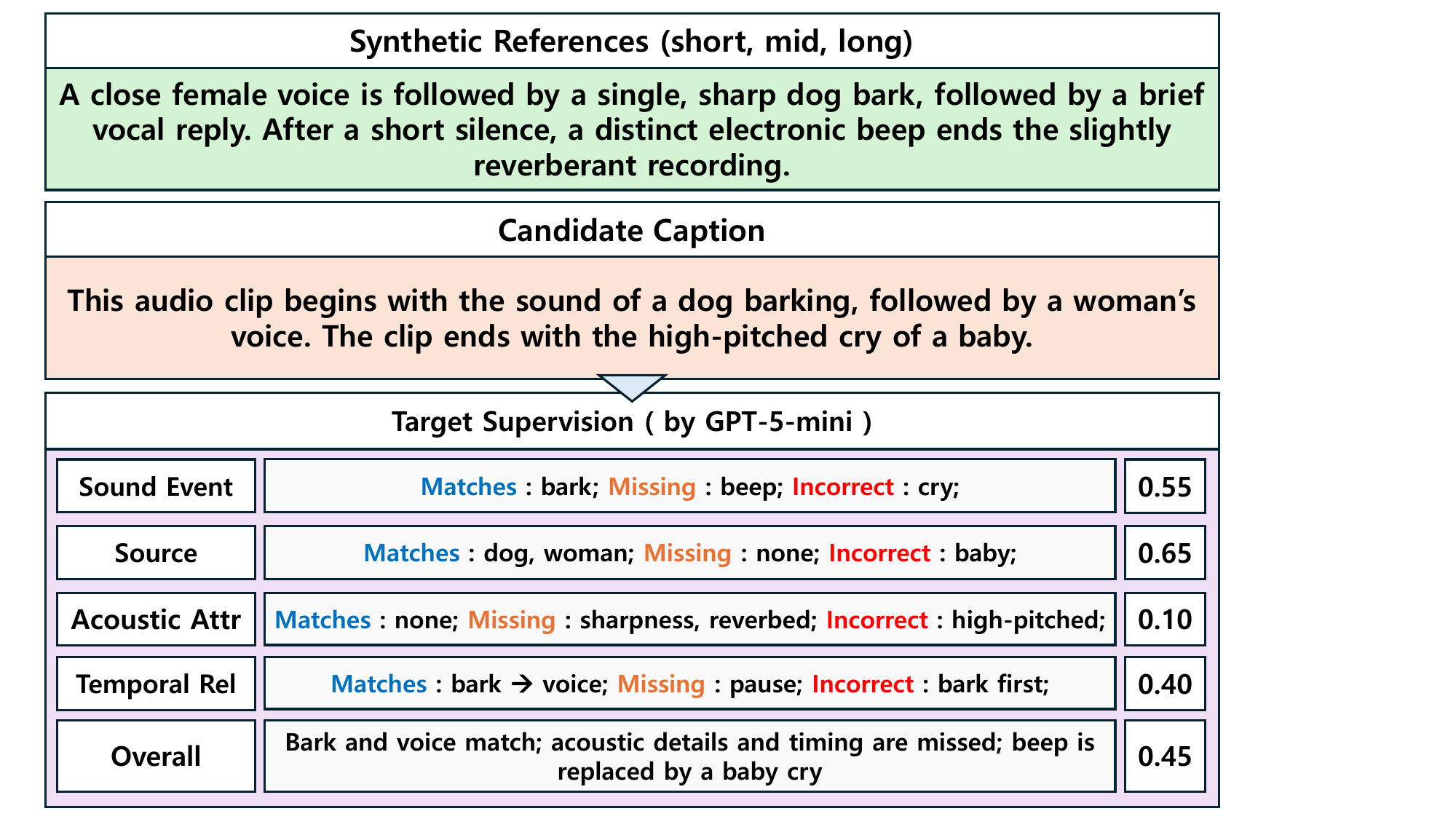}
        \par\smallskip
        {\footnotesize (a) \dataset{} training example\par}
    \end{minipage}\hfill
    \begin{minipage}[t]{0.49\linewidth}
        \centering
        \includegraphics[width=\linewidth,trim=24bp 3bp 151bp 4bp,clip]{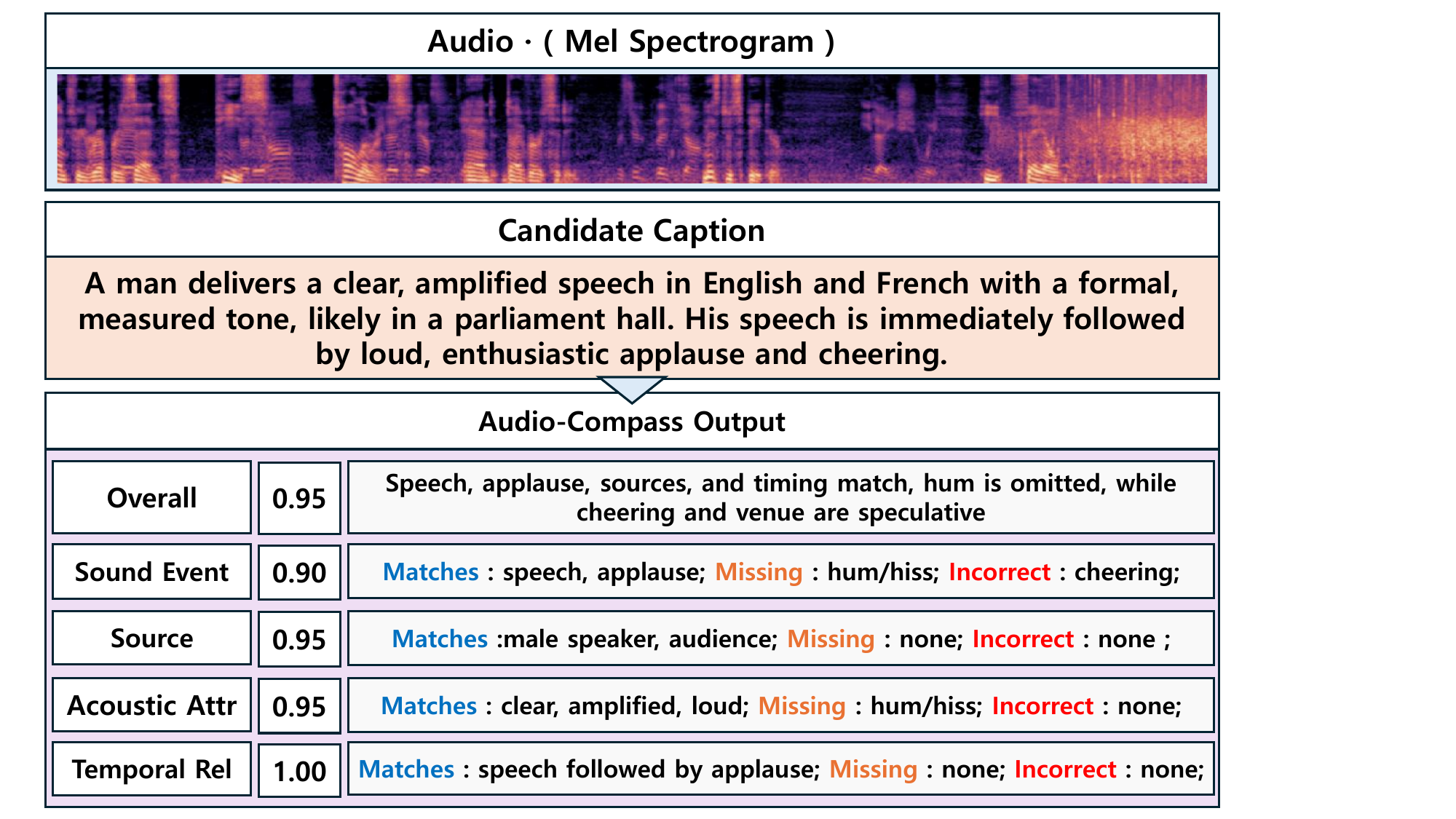}
        \par\smallskip
        {\footnotesize (b) \model{} output example\par}
    \end{minipage}
    \caption{Examples of component-wise supervision and reference-free evaluation.
    (a) A \dataset{} training example with synthetic references, a candidate caption, and GPT-5-mini target scores and rationales.
    (b) \model{} output given an audio clip and a candidate caption.}
    \label{fig:qualitative_examples}
\end{figure}

\paragraph{\dataset{} statistics.}
The dataset comprises 116k samples (100k original or shortened and 16k perturbed candidates) across 19.5k audios.
We split by audio ID into 105k training samples from 17.5k audios, with approximately 5.5k samples from 1k audios each for validation and testing.
See Appendices~\ref{sec:appendix_dataset} and~\ref{sec:appendix_training} for detailed statistics and training formats.
Figure~\ref{fig:qualitative_examples} shows examples of \dataset{} training data and \model{} outputs.

\subsection{\model{}: Reference-Free Judge Training}

\paragraph{Supervised fine-tuning.}
We fine-tune Qwen3-Omni-30B-A3B-Instruct on \dataset{}, replacing the teacher's textual references with audio inputs.
Given $\mathcal{D}=\{(a_i,x_i,y_i,t_i)\}_{i=1}^{N}$, where $a_i$, $x_i$, $y_i$, and $t_i$ denote the audio, evaluation instruction, candidate caption, and teacher-generated target, respectively, we minimize the autoregressive negative log-likelihood:
\[
\mathcal{L}_{\mathrm{SFT}}(\theta)
=
-\frac{1}{N}
\sum_{i=1}^{N}
\sum_{j=1}^{|t_i|}
\log P_{\theta}
\left(
t_{i,j}
\mid
t_{i,<j}, a_i, x_i, y_i
\right).
\]
At inference, \model{} generates overall and component-wise scores and rationales directly from audio and candidate captions without references or the teacher model.

\begingroup

\paragraph{Continuous scoring heads.}
To explicitly optimize numerical score errors rather than token prediction, we augment the SFT-trained \model{} with an MLP head mapping the final-layer hidden state of the last input token to one overall and four component scores in $[0,1]$.
We minimize mean squared error against teacher scores from \dataset{}, using either a frozen backbone or joint LoRA adaptation.
Both variants predict scores without generating rationales.
Training details are provided in Appendix~\ref{sec:appendix_scoring_heads}.
\endgroup

\section{Compass-Hallucination Benchmark}
\label{sec:new_benchmarks}
\label{sec:compass_hallucination}
BRACE-Hallucination~\citep{guo2025brace} primarily evaluates Source substitutions. However, hallucinations in audio captions are not limited to sound sources and can occur across multiple semantic components. We therefore introduce \textbf{Compass-Hallucination} to additionally assess Sound Event, Acoustic Attribute, and Temporal Relation errors. Each pair contrasts a human caption with a targeted negative, such as changing \textit{playing a guitar loudly} to \textit{playing a guitar quietly}. Including the original Source pairs, the benchmark contains 4,839 pairs across four semantic components. A pair is correct when the human caption receives a strictly higher overall score than its negative; ties count as incorrect. We report accuracy per component and their unweighted macro-average. Construction and filtering details appear in Appendix~\ref{sec:appendix_compass_hallucination} and Figure~\ref{fig:compass_hallucination_construction}.

\section{Experimental Results}\label{sec:experiments}
\subsection{Baselines and \model{}}
\label{sec:baselines}
\paragraph{{\model{} evaluation.}}
We evaluate \model{}, using the overall score from the five-dimensional score-and-rationale prompt (Figure~\ref{fig:judge_evaluation}). {Frozen and LoRA scoring heads also use their overall prediction by default (Appendix~\ref{sec:appendix_scoring_heads}); axis-wise analyses specify the selected component.}

\paragraph{Baselines.}
Embedding-based metrics include MS-CLAP, LAION-CLAP, M2D-CLAP, Human-CLAP~\citep{elizalde2023clap,wu2023laionclap,niizumi2025m2d,takano2025human}, and frame-level PE-A-Frame~\citep{vyas2026pushing}. LALM judges include Qwen3-Omni-Instruct, Gemini-3-Flash, Gemini-3.1-Pro, and AnyAudio-Judge~\citep{xu2025qwen3,Deepmind2025gemini3flash,li2026anyaudiojudge}. We report raw overall scores using the FLEUR prompt and additionally apply probability-based FLEUR smoothing to open-weight models~\citep{lee2024fleur}. Detailed settings and the smoothing formula appear in Appendix~\ref{sec:appendix_evaluation_settings}. FENSE and CLAIR-A~\citep{zhou2022fense,wu2025claira} provide reference-based comparisons where human captions are available.

\paragraph{Metric mixing.}
CAF-Score~\citep{lee2026cafscore} combines CLAP similarity and FLEUR scores as $S=\alpha S_{\mathrm{CLAP}}+(1-\alpha)S_{\mathrm{FLEUR}}$, with $\alpha=0.8$. {For scoring heads, we replace $S_{\mathrm{FLEUR}}$ with the predicted score and fix $\alpha=0.5$ across benchmarks.}

\subsection{Evaluation Benchmarks}
Alongside Compass-Hallucination (Section~\ref{sec:new_benchmarks}), we use three existing benchmarks.
\textbf{BRACE-Main}~\citep{guo2025brace} measures pairwise agreement with human preferences over 2,496 caption pairs from 575 AudioCaps/Clotho clips, covering human--human, human--machine, and machine--machine pairs.
\textbf{RELATE}~\citep{kanamori25_interspeech} supplies human scores for overall relevance (REL), sound-event inclusion (IS), and ordering (OS) on natural and synthesized audio.
\textbf{PAM}~\citep{deshmukh2024pam} provides listening-test ratings for original AudioCaps and generated audio; we use its audio--text relevance scores.
We measure RELATE/PAM agreement using Spearman's rank correlation coefficient (SRCC).


\label{sec:compass_hallucination_results}
\begin{table}[!ht]
\centering
\definecolor{compasshighlight}{HTML}{DFEBF7}
\caption{Pairwise accuracy (\%, $\uparrow$) on Compass-Hallucination. Ties count as incorrect. Bold and underlined values denote the best and second-best results.}
\label{tab:compass_hallucination_main}
\small
\setlength{\tabcolsep}{3pt}
\renewcommand{\arraystretch}{1.05}
\begin{tabularx}{\linewidth}{l*{5}{>{\centering\arraybackslash}X}}
\toprule
Model (Method) & Sound & Source & Acoustic & Temporal & Macro \\
 & Event & & Attribute & Relation & Avg. \\
\midrule
\midrule
\multicolumn{6}{c}{\textbf{Reference-free}} \\
\midrule
\midrule
\multicolumn{6}{c}{\textit{CLAP-based scoring}} \\
\midrule
MS-CLAP & 85.75 & 84.06 & 70.19 & 45.60 & 71.40 \\
LAION-CLAP & 83.67 & 86.43 & 69.39 & 61.00 & 75.12 \\
M2D-CLAP & 85.38 & 85.49 & 66.35 & 61.44 & 74.66 \\
Human-CLAP & 83.76 & 81.79 & 70.51 & 70.16 & 76.55 \\
PE-A-Frame & 88.70 & 85.74 & 66.35 & 40.40 & 70.30 \\
\midrule
\multicolumn{6}{c}{\textit{LALM-as-a-Judge (text token output)}} \\
\midrule
Qwen3-Omni-Instruct & 62.87 & 80.26 & 41.51 & 32.83 & 54.37 \\
Gemini-3-Flash & 65.34 & 90.08 & 46.47 & 44.81 & 61.67 \\
Gemini-3.1-Pro & 41.12 & 81.15 & 19.55 & 19.01 & 40.21 \\
\rowcolor{compasshighlight}
\textbf{\model{}} & 85.66 & 90.62 & 69.87 & 67.96 & 78.53 \\
\midrule
\multicolumn{6}{c}{\textit{LALM-as-a-Judge (Score smoothing using FLEUR)}} \\
\midrule
AnyAudio-Judge & 83.57 & 85.49 & 64.10 & 63.82 & 74.25 \\
Qwen3-Omni-Instruct & 90.60 & \textbf{97.78} & 76.28 & 74.91 & 84.89 \\
\quad + MS-CLAP & \underline{92.69} & 96.54 & \underline{78.85} & 60.12 & 82.05 \\
\quad + M2D-CLAP & \textbf{93.92} & \underline{96.99} & 77.08 & \underline{75.00} & \underline{85.75} \\
\rowcolor{compasshighlight}
\textbf{\model{}} & 91.36 & 96.54 & \textbf{81.25} & \textbf{79.93} & \textbf{87.27} \\
\midrule
\midrule
\multicolumn{6}{c}{\textbf{Reference-based}} \\
\midrule
\midrule
FENSE & 89.55 & \textbf{96.10} & 74.36 & 59.15 & 79.79 \\
CLAIR-A & \textbf{97.06} & 95.21 & \textbf{92.63} & \textbf{74.21} & \textbf{89.78} \\
\bottomrule
\end{tabularx}
\par\vspace{3pt}
\begin{minipage}{\linewidth}
\footnotesize
\end{minipage}
\end{table}

\subsection{Results on Compass-Hallucination}
Across all evaluated methods, pairwise accuracies are consistently higher for Sound Event and Source than for Acoustic Attribute and Temporal Relation (Table~\ref{tab:compass_hallucination_main}). This pattern suggests that, on this benchmark, existing evaluators more readily distinguish errors in sound events and sources than in acoustic characteristics and temporal relationships.
Without score smoothing, the baseline LALM judges underperform CLAP-based metrics in macro-average accuracy. Frequent ties in discrete score outputs contribute to this limitation, as tied pairs are counted as incorrect. For example, Qwen3-Omni-Instruct produces ties on 1,784 of 4,839 pairs. Applying FLEUR smoothing eliminates these ties and increases its macro-average accuracy from 54.37\% to 84.89\%.

Among reference-free evaluators, CAF-Score with M2D-CLAP leads on Sound Event, while Qwen3-Omni-Instruct with FLEUR leads on Source. Audio-Compass with FLEUR smoothing achieves the highest pairwise accuracies on Acoustic Attribute (81.25\%) and Temporal Relation (79.93\%), exceeding the strongest competitors by 2.40 and 4.93 percentage points, respectively. Its macro-average accuracy (87.27\%) also leads reference-free evaluators. {Results for scoring-head variants are reported in Appendix~\ref{sec:appendix_scoring_heads}.}
\FloatBarrier

\subsection{Results on BRACE-Main}

\begin{table}[!ht]
\centering
\definecolor{bracehighlight}{HTML}{DFEBF7}
\caption{Pairwise accuracy (\%, $\uparrow$) on BRACE-Main. Ties count as incorrect. Bold and underlined values denote the best and second-best results, respectively, within each of the reference-free and reference-based groups.}
\label{tab:main_table}
\small
\setlength{\tabcolsep}{1.5pt}
\renewcommand{\arraystretch}{1.05}
\begin{tabularx}{\linewidth}{l*{9}{>{\centering\arraybackslash}X}}
\toprule
\multirow{2}{*}{Model (Method)} & \multicolumn{4}{c}{AudioCaps} & \multicolumn{4}{c}{Clotho} & \multirow{2}{*}{Overall} \\
\cmidrule(lr){2-5}\cmidrule(lr){6-9}
 & HH & HM & MM & Total & HH & HM & MM & Total & \\
\midrule
\midrule
\multicolumn{10}{c}{\textbf{Reference-free}} \\
\midrule
\midrule
\multicolumn{10}{c}{\textit{CLAP-based scoring}} \\
\midrule
MS-CLAP & 64.03 & 48.76 & 55.08 & 53.71 & 67.07 & 70.92 & 65.93 & 67.95 & 61.42 \\
LAION-CLAP & 63.31 & 77.30 & 65.42 & 69.78 & 59.28 & 75.64 & 65.63 & 68.62 & 69.15 \\
M2D-CLAP & 65.47 & 80.22 & 63.99 & 70.48 & 67.66 & 66.21 & 62.81 & 64.69 & 67.35 \\
Human-CLAP & 59.71 & 71.24 & 64.35 & 66.46 & 56.89 & 73.08 & 65.33 & 67.21 & 66.87 \\
PE-A-Frame & 43.88 & 62.25 & 54.55 & 56.24 & 55.69 & 67.39 & 57.48 & 60.99 & 58.81 \\
\midrule
\multicolumn{10}{c}{\textit{LALM-as-a-Judge (text token output)}} \\
\midrule
Qwen3-Omni-Instruct & 16.55 & 48.54 & 41.00 & 40.96 & 35.93 & 54.62 & 45.04 & 47.52 & 44.51 \\
Gemini-3-Flash & 31.65 & 60.90 & 55.97 & 54.93 & 41.92 & 65.42 & 48.74 & 54.18 & 54.53 \\
Gemini-3.1-Pro & 5.04 & 38.43 & 38.15 & 34.24 & 7.19 & 35.95 & 36.30 & 32.57 & 33.33 \\
\rowcolor{bracehighlight}
\textbf{\model{} } & 53.24 & 79.33 & 60.78 & 67.07 & 65.87 & 63.85 & 61.19 & 62.77 & 64.74 \\
\midrule
\multicolumn{10}{c}{\textit{LALM-as-a-Judge (Score smoothing using FLEUR) }} \\
\midrule
AnyAudio-Judge & 42.45 & 64.27 & 60.25 & 59.65 & 56.89 & 66.01 & 57.93 & 60.84 & 60.30 \\
Qwen3-Omni-Instruct & 53.24 & 78.65 & 66.31 & 69.52 & 67.66 & 74.66 & 61.63 & 67.28 & 68.31 \\
\quad + MS-CLAP & 64.03 & 60.67 & 63.99 & 62.71 & 67.66 & \textbf{79.17} & \underline{70.07} & \textbf{73.21} & 68.39 \\
\quad + M2D-CLAP & \underline{67.63} & 86.97 & 67.91 & 75.28 & 70.66 & 77.80 & 66.52 & 71.28 & 73.11 \\
\rowcolor{bracehighlight}
\textbf{\model{} } & 58.99 & 82.92 & 67.56 & 72.49 & 70.06 & 70.92 & 69.48 & 70.10 & 71.19 \\
\midrule
\multicolumn{10}{c}{\textit{Scoring head variants \& metric mixing}} \\
\midrule
\rowcolor{bracehighlight}
\textbf{Frozen Audio-Compass + head} & 59.71 & 79.78 & 66.31 & 70.74 & \underline{71.26} & 73.48 & 69.04 & 70.98 & 70.87 \\
\rowcolor{bracehighlight}
\quad + LAION-CLAP & \textbf{69.78} & \underline{89.44} & \textbf{70.77} & \underline{77.90} & 70.06 & \underline{78.19} & 69.33 & \underline{72.76} & \textbf{75.12} \\
\rowcolor{bracehighlight}
\textbf{Audio-Compass + LoRA + head} & 61.15 & 82.70 & 68.98 & 73.36 & \textbf{74.25} & 72.89 & 69.93 & 71.58 & 72.40 \\
\rowcolor{bracehighlight}
\quad + LAION-CLAP & \textbf{69.78} & \textbf{91.24} & \underline{69.70} & \textbf{78.08} & 70.06 & 75.64 & \textbf{70.22} & 72.24 & \underline{74.92} \\
\midrule
\midrule
\multicolumn{10}{c}{\textbf{Reference-based}} \\
\midrule
\midrule
FENSE & \underline{61.15} & \underline{84.49} & \underline{67.38} & \underline{73.28} & \textbf{56.89} & \underline{84.68} & \underline{64.15} & \underline{70.98} & \underline{72.04} \\
CLAIR-A & \textbf{66.19} & \textbf{90.79} & \textbf{67.74} & \textbf{76.51} & \underline{56.29} & \textbf{91.94} & \textbf{65.63} & \textbf{74.39} & \textbf{75.36} \\
\bottomrule
\end{tabularx}
\par\vspace{3pt}
\begin{minipage}{\linewidth}
\footnotesize
HH, HM, and MM denote human--human, human--machine, and machine--machine caption pairs, respectively.
CAF-Score combines Qwen3-Omni-Instruct (FLEUR) with the indicated CLAP model.
{Scoring heads use their overall prediction; metric mixing uses $\alpha=0.5$. The two mixing configurations with the highest Overall accuracy are shown; complete results are provided in Appendix~\ref{sec:appendix_scoring_heads}.}
\end{minipage}
\end{table}

\paragraph{BRACE-Main Results.}
On BRACE-Main (Table~\ref{tab:main_table}), \model achieves the highest overall pairwise accuracy among the raw-score LALM judges, outperforming both proprietary Gemini-series models.
{Applying FLEUR score smoothing improves accuracy to 71.19\%, exceeding the evaluated standalone CLAP-based metrics and other LALM judges. CAF-Score (M2D-CLAP) combines FLEUR-smoothed LALM scores with CLAP similarity to reach 73.11\%, exceeding standalone \model{} (FLEUR) and both additionally trained heads (70.87\% frozen; 72.40\% LoRA). Mixing the heads' overall predictions with LAION-CLAP ($\alpha=0.5$) yields 75.12\% and 74.92\%, respectively, the two highest reference-free accuracies among compared methods, approaching reference-based CLAIR-A (75.36\%). This may reflect complementary signals: LAION-CLAP's event-centric similarity can supplement \model{}'s broader component-wise evaluation to better match human preferences.}

\subsection{Results on RELATE and PAM}
\begin{table}[!htb]
\centering
\definecolor{relatehighlight}{HTML}{DFEBF7}
\caption{Spearman correlation (SRCC; higher is better) with human ratings on RELATE and PAM. {Audio-Compass variants use their overall score.}}
\label{tab:relate_pam_srcc}
\begingroup
\small
\setlength{\tabcolsep}{3pt}
\begin{tabularx}{\textwidth}{@{}l*{4}{>{\centering\arraybackslash}X}@{}}
\toprule
\multirow{2}{*}{\textbf{Model (Method)}} & \multicolumn{3}{c}{\textbf{RELATE}} & \textbf{PAM} \\
\cmidrule(lr){2-4}\cmidrule(lr){5-5}
 & REL & IS & OS & REL \\
\midrule
\multicolumn{5}{c}{\textit{CLAP-based scoring}} \\
\midrule
MS-CLAP & 0.380 & 0.341 & 0.295 & 0.312 \\
M2D-CLAP & 0.457 & 0.400 & 0.390 & 0.548 \\
Human-CLAP & 0.463 & 0.423 & 0.267 & 0.557 \\
PE-A-Frame & 0.473 & 0.431 & 0.304 & 0.380 \\
\midrule
\multicolumn{5}{c}{\textit{LALM-as-a-Judge (raw scores)}} \\
\midrule
Qwen3-Omni-Instruct & 0.432 & 0.396 & 0.367 & 0.384 \\
Gemini-3-Flash & 0.293 & 0.302 & 0.250 & 0.369 \\
Gemini-3.1-Pro & 0.177 & 0.162 & 0.166 & 0.294 \\
\rowcolor{relatehighlight}
\textbf{\model{}} & 0.428 & 0.378 & 0.404 & 0.636 \\
\midrule
\multicolumn{5}{c}{\textit{LALM-as-a-Judge (Score smoothing using FLEUR)}} \\
\midrule
AnyAudio-Judge & 0.381 & 0.398 & 0.365 & 0.601 \\
Qwen3-Omni-Instruct & 0.419 & 0.386 & 0.381 & 0.426 \\
\quad + MS-CLAP & 0.329 & 0.402 & 0.361 & 0.483 \\
\quad + M2D-CLAP & \textbf{0.520} & 0.447 & 0.436 & 0.606 \\
\rowcolor{relatehighlight}
\textbf{\model{}} & 0.408 & 0.365 & 0.402 & 0.628 \\
\midrule
\multicolumn{5}{c}{\textit{Scoring head variants \& metric mixing}} \\
\midrule
\rowcolor{relatehighlight}
\textbf{Frozen Audio-Compass + head} & 0.417 & 0.378 & 0.412 & 0.595 \\
\rowcolor{relatehighlight}
\quad + Human-CLAP & 0.506 & \underline{0.462} & 0.378 & \underline{0.657} \\
\rowcolor{relatehighlight}
\quad + M2D-CLAP & 0.482 & 0.428 & \underline{0.451} & \textbf{0.664} \\
\rowcolor{relatehighlight}
\textbf{Audio-Compass + LoRA + head} & 0.431 & 0.396 & 0.436 & 0.598 \\
\rowcolor{relatehighlight}
\quad + Human-CLAP & \underline{0.512} & \textbf{0.472} & 0.397 & 0.654 \\
\rowcolor{relatehighlight}
\quad + M2D-CLAP & 0.484 & 0.439 & \textbf{0.470} & \textbf{0.664} \\
\bottomrule
\end{tabularx}
\par\vspace{3pt}
\begin{minipage}{\linewidth}
\footnotesize
{Scoring heads use their overall score; indented rows mix it with the indicated CLAP model ($\alpha=0.5$). Bold and underlined values mark the best and second-best distinct results per column; ties at the displayed precision share emphasis. Axis-wise results are analyzed in Table~\ref{tab:relate_pam_axis_wise}; full results are in Appendix~\ref{sec:appendix_scoring_heads}.}
\end{minipage}
\endgroup
\end{table}

\begingroup

We measure agreement with human judgments using Spearman's rank correlation coefficient (SRCC). Table~\ref{tab:relate_pam_srcc} compares the overall score of each \model{} variant.

\paragraph{Evaluation after supervised fine-tuning.}
After SFT on \dataset{}, \model{} achieves the highest SRCC among generative LALM judges on RELATE(OS) (0.404) and PAM (0.636), improving over its base model (0.367 and 0.384). These results indicate strong sensitivity to event ordering and effective assessment of audio--text relevance. However, its overall score does not lead on RELATE(REL) or IS. One possible explanation is that \model{} learns to assess sound events, sources, acoustic attributes, and temporal relations separately, whereas relevance and inclusion judgments may place greater emphasis on sound-event alignment (Appendix~\ref{sec:human_bias}). Its broader evaluation criteria may therefore not translate into uniformly higher agreement across tasks.

\paragraph{Regression-based score prediction.}
We next train continuous scoring heads on the same teacher scores using a regression loss, with either a frozen backbone or LoRA adaptation. The LoRA head improves OS correlation to 0.436.

\paragraph{Complementary metric mixing.}
Mixing the heads' overall scores with CLAP ($\alpha=0.5$) yields further gains. The LoRA head with Human-CLAP reaches 0.472 on IS, while M2D-CLAP raises its OS correlation to 0.470. Both heads reach 0.664 on PAM with M2D-CLAP. These are the highest correlations on IS, OS, and PAM among the methods in Table~\ref{tab:relate_pam_srcc}; on REL, CAF-Score remains strongest (0.520 vs.\ 0.512 for the best head mixture). These results support the value of supervision derived from high-quality synthetic references for overall scoring and metric mixing. We next examine the strengths of individual semantic scores in Section~\ref{sec:axis_wise_scores}, focusing on Sound Event for IS and Temporal Relation for OS.
\endgroup

\subsection{{Strengths of Axis-wise Scores}}
\label{sec:axis_wise_scores}
\begin{table}[!ht]
\centering
\definecolor{axishighlight}{HTML}{DFEBF7}
\caption{Axis-wise score analysis of \model{} on RELATE and PAM (SRCC, $\uparrow$).}
\label{tab:relate_pam_axis_wise}
\begingroup
\small
\setlength{\tabcolsep}{3pt}
\begin{tabularx}{\linewidth}{@{}l*{2}{>{\centering\arraybackslash}X}c>{\centering\arraybackslash}X@{}}
\toprule
\multirow{2}{*}{Model (Method)} & \multicolumn{3}{c}{RELATE} & PAM \\
\cmidrule(lr){2-4}\cmidrule(lr){5-5}
 & REL & IS & OS & REL \\
\midrule
\multicolumn{5}{c}{\textit{Baselines}} \\
\midrule
AnyAudio-Judge & 0.381 & 0.398 & 0.365 & 0.601 \\
PE-A-Frame & 0.473 & 0.431 & 0.304 & 0.380 \\
Qwen3-Omni-Instruct + M2D-CLAP & 0.520 & 0.447 & 0.436 & 0.606 \\
\midrule
\multicolumn{5}{c}{\textit{Scoring head variants \& metric mixing}} \\
\midrule
\textit{Head output} & \textit{Sound Event} & \textit{Sound Event} & \textit{Temporal Relation} & \textit{Sound Event} \\
\midrule
\rowcolor{axishighlight}
Frozen Audio-Compass + head & 0.485 & 0.437 & 0.403 & 0.614 \\
\rowcolor{axishighlight}
\quad + Human-CLAP & \textbf{0.541} & \textbf{0.492} & 0.409 & 0.675 \\
\rowcolor{axishighlight}
\quad + M2D-CLAP & 0.531 & \underline{0.471} & 0.448 & 0.670 \\
\rowcolor{axishighlight}
Audio-Compass + LoRA + head & 0.474 & 0.433 & \underline{0.487} & 0.627 \\
\rowcolor{axishighlight}
\quad + Human-CLAP & \underline{0.539} & \textbf{0.492} & 0.472 & \textbf{0.685} \\
\rowcolor{axishighlight}
\quad + M2D-CLAP & 0.515 & 0.465 & \textbf{0.521} & \underline{0.677} \\
\bottomrule
\end{tabularx}
\par\vspace{3pt}
\begin{minipage}{\linewidth}
\footnotesize
{Baselines retain their settings from Table~\ref{tab:relate_pam_srcc}. Each head output is fixed within its column; all mixtures use $\alpha=0.5$. Bold and underlined values mark the best and second-best distinct SRCC per column, with ties at the displayed precision sharing emphasis. Additional CLAP and output-axis results are in Appendix~\ref{sec:appendix_scoring_heads}.}
\end{minipage}
\endgroup
\end{table}

{Table~\ref{tab:relate_pam_axis_wise} examines strengths that are less apparent in the comparison of overall scores of Table~\ref{tab:relate_pam_srcc}. We focus on Sound Event for IS and Temporal Relation for OS, matching the semantic capability assessed by each task. Sound Event is also evaluated on REL and PAM; all mixtures retain $\alpha=0.5$.}

\paragraph{{Temporal relation scoring.}}
{The LoRA head's Temporal Relation score achieves 0.487 on OS without metric mixing, exceeding both its overall score and CAF-Score (0.436 each), as well as its mixture of the overall score and M2D-CLAP (0.470). This result demonstrates strong standalone sensitivity to temporal ordering, consistent with the gains on Compass-Hallucination (Table~\ref{tab:compass_hallucination_main}). Mixing Temporal Relation with M2D-CLAP further raises correlation to 0.521, the highest among the evaluated methods.}

\paragraph{{Sound-event scoring.}}
{On IS, the Frozen and LoRA Sound Event scores reach 0.437 and 0.433, exceeding their overall scores (0.378 and 0.396) and PE-A-Frame (0.431). With Human-CLAP, both reach 0.492, surpassing CAF-Score (0.447) and the corresponding mixtures of their overall scores (0.462 and 0.472). Thus, the component scores retain competitive sound-event judgments alongside the model's strength in temporal ordering, and complementary CLAP signals yield the strongest IS performance among the evaluated methods.}

{Beyond IS and OS, Sound Event with Human-CLAP reaches 0.541 on REL with the Frozen head and 0.685 on PAM with the LoRA head. Together, Tables~\ref{tab:relate_pam_srcc} and~\ref{tab:relate_pam_axis_wise} show that our synthetic supervision supports both overall and component-wise evaluation: individual semantic scores provide strong standalone judgments, particularly for temporal ordering, and serve as a basis for further gains through complementary metric mixing.}

\section{Related Work}\label{sec:related_work}
\subsection{Audio-Text Semantic Alignment Metrics}
Audio captioning is typically evaluated with \textit{reference-based} metrics adapted from machine translation and image captioning, including BLEU \citep{papineni2002bleu}, ROUGE \citep{lin2004rouge}, METEOR \citep{banerjee2005meteor}, CIDEr \citep{vedantam2015cider}, and FENSE \citep{zhou2022fense}. CLAIR-A\citep{wu2025claira} uses LLMs to provide holistic semantic scores and natural-language explanations. X-ACE \citep{wang2024x} decomposes captions into four semantic factors—sound event, source, attribute, and relation—and evaluates each factor through graph-based matching against fine-grained references, enabling factor-wise assessment and more interpretable diagnosis of semantic errors. However, all of these approaches require reference captions.

\textit{Reference-free} metrics instead directly measure audio--text correspondence. Contrastive Language–Audio Pretraining (CLAP)-based methods including MS-CLAP\citep{elizalde2023clap}, LAION-CLAP\citep{wu2023laionclap}, and M2D-CLAP\citep{niizumi2025m2d} learn a shared embedding space for audio and text. CLAPScore \citep{xiao2024reference} uses pretrained CLAP representations to compute semantic similarity between raw audio and text. Human-CLAP \citep{takano2025human} fine-tunes pretrained LAION-CLAP using human subjective scores, thereby directly incorporating human judgments into audio--text alignment scoring. However, these metrics typically summarize audio--text alignment as a single similarity score, providing limited specific explanation of semantic errors.

\subsection{Multimodal LLMs as Judges}
Following LLM-as-a-Judge approaches~\citep{zheng2023judging, kim2024prometheus}, multimodal large language models (MLLMs) have recently been explored as evaluators that directly assess the quality and grounding of generated text outputs with respect to multimodal inputs such as image~\citep{lee2024prometheus}, video~\citep{waheed2026videojudge}. In the audio domain, AnyAudio-Judge~\citep{li2026anyaudiojudge} is a dedicated 30B evaluator trained on a 105K-sample corpus that dynamically decomposes each instruction into multiple binary rubric items, evaluates them individually, and aggregates their satisfaction probabilities into an overall alignment score. On one hand, CAF-Score \citep{lee2026cafscore} uses LALMs for pointwise scoring, but raw discrete scores often produce ties. It therefore applies FLEUR-style score smoothing~\citep{lee2024fleur} and combines the resulting score with CLAP, while still providing only a holistic evaluation. Consequently, existing LALM-based audio judges remain limited in identifying which semantic components are aligned or mismatched.

\section{Conclusion}\label{sec:conclusion}
We introduced \textbf{\model}, a reference-free evaluator that provides overall and component-wise scores with structured rationales, and \textbf{\dataset}, a dataset of 105k fine-grained caption evaluations.
Human validation supports the quality of the synthetic references and teacher supervision used for training.
We also introduced \textbf{Compass-Hallucination} for component-wise error detection.
\model{} improves detection of acoustic-attribute and temporal-relation errors on Compass-Hallucination and achieves competitive agreement with human judgments across caption-ranking and audio--text relevance tasks.
{
Continuous scoring heads trained on the same teacher scores demonstrate that \dataset{} supports direct component-wise scoring without autoregressive decoding.
The LoRA head's Temporal Relation score outperforms CAF-Score on RELATE(OS) without metric mixing.
These findings highlight the quality of our component-wise supervision and suggest that \dataset{} provides a promising foundation for fine-grained reward modeling.
}
Together, our model, dataset, and benchmarks support more comprehensive and explainable audio--text evaluation.
\clearpage

\subsection*{AI Use Statement}
Generative AI tools were used throughout this work for research assistance, dataset construction, software development, and manuscript preparation. For dataset construction, we used outputs from 13 audio-language captioning systems to construct a diverse candidate-caption pool. GPT-5-mini was further used to consolidate selected model outputs into synthetic high-quality reference captions, generate data augmentations, and produce component-wise evaluation supervision, as described in Sec.~2 and Appendix~\ref{sec:appendix_construction}. We also used OpenAI Codex to assist with code generation and debugging. In addition, ChatGPT was used to support literature retrieval and discovery, research ideation and execution, drafting portions of the manuscript, and improving the clarity and readability of the writing. The authors reviewed the resulting research artifacts and take responsibility for the final content of the paper.
\subsection*{Ethics Statement}
Human validation of the synthetic references and teacher supervision is described in Appendix~\ref{sec:appendix_human_validation}.

Our training data were constructed using outputs from multiple audio-language models and GPT-5-mini. These synthetic annotations may inherit errors or biases from the models used during data construction. We therefore treat them as training supervision rather than human-verified ground truth and evaluate our model against independent human judgments.
\section*{Reproducibility Statement}
We provide detailed descriptions of the dataset construction pipeline, model training procedure, evaluation protocols, prompts, and experimental settings in the main paper and appendix. To further support reproducibility and future research, we plan to publicly release Audio-Compass, the Compass-105k training dataset, the Compass-Hallucination benchmark, as well as the training and evaluation code after the conclusion of the ICLR 2027 review process.

\bibliography{references/iclr2027_conference}

@inproceedings{waheed2026videojudge,
  title={Videojudge: Bootstrapping enables scalable supervision of mllm-as-a-judge for video understanding},
  author={Waheed, Abdul and Wu, Zhen and Alharthi, Dareen and Kim, Seungone and Raj, Bhiksha},
  booktitle={International Conference on Learning Representations},
  volume={2026},
  pages={103923--103955},
  year={2026}
}

@inproceedings{lee2024prometheus,
  title={Prometheus-vision: Vision-language model as a judge for fine-grained evaluation},
  author={Lee, Seongyun and Kim, Seungone and Park, Sue and Kim, Geewook and Seo, Minjoon},
  booktitle={Findings of the Association for Computational Linguistics: ACL 2024},
  pages={11286--11315},
  year={2024}
}

@article{Weng2025CaptionTR,
  title={Caption This, Reason That: VLMs Caught in the Middle},
  author={Zi-Han Weng and Lucas Gomez and Taylor Webb and Pouya Bashivan},
  journal={ArXiv},
  year={2025},
  volume={abs/2505.21538},
  url={https://api.semanticscholar.org/CorpusID:278959992}
}

@inproceedings{ma2026omni,
  title={Omni-captioner: Data pipeline, models, and benchmark for omni detailed perception},
  author={Ma, Ziyang and Xu, Ruiyang and Xing, Zhenghao and Chu, Yunfei and Wang, Yuxuan and He, Jinzheng and Xu, Jin and Heng, Pheng-Ann and Yu, Kai and Lin, Junyang and others},
  booktitle={International Conference on Learning Representations},
  volume={2026},
  pages={132277--132304},
  year={2026}
}

@inproceedings{ghosh2025af3,
 author = {Ghosh, Sreyan and Goel, Arushi and Kim, Jaehyeon and Kumar, Sonal and Kong, Zhifeng and Lee, Sang-gil and Yang, Chao-Han and Duraiswami, Ramani and Manocha, Dinesh and Valle, Rafael and Catanzaro, Bryan},
 booktitle = {Advances in Neural Information Processing Systems},
 doi = {10.52202/085713-1396},
 editor = {D. Belgrave and C. Zhang and H. Lin and R. Pascanu and P. Koniusz and M. Ghassemi and N. Chen},
 pages = {41819--41886},
 publisher = {Curran Associates, Inc.},
 title = {Audio Flamingo 3: Advancing Audio Intelligence with Fully Open Large Audio Language Models},
 url = {https://proceedings.neurips.cc/paper_files/paper/2025/file/3babb6b453cb59d87cb58a1219ef914b-Paper-Conference.pdf},
 volume = {38, Main Conference},
 year = {2025}
}

@article{ghosh2026afnext,
  title={Audio flamingo next: Next-generation open audio-language models for speech, sound, and music},
  author={Ghosh, Sreyan and Goel, Arushi and Jayakumar, Kaousheik and Koroshinadze, Lasha and Anand, Nishit and Kong, Zhifeng and Gururani, Siddharth and Lee, Sang-gil and Kim, Jaehyeon and Aljafari, Aya and others},
  journal={arXiv preprint arXiv:2604.10905},
  year={2026}
}

@article{ghosh2025af2,
  title={Audio flamingo 2: An audio-language model with long-audio understanding and expert reasoning abilities},
  author={Ghosh, Sreyan and Kong, Zhifeng and Kumar, Sonal and Sakshi, S and Kim, Jaehyeon and Ping, Wei and Valle, Rafael and Manocha, Dinesh and Catanzaro, Bryan},
  journal={arXiv preprint arXiv:2503.03983},
  year={2025}
}

@misc{Deepmind2025gemini3flash,
  author       = {{Google DeepMind}},
  title        = {Gemini 3 Flash Model Card},
  year         = {2025},
  howpublished = {\url{https://deepmind.google/models/model-cards/gemini-3-flash/}},
  note         = {Published December 17, 2025}
}

@article{singh2025openai,
  title={Openai gpt-5 system card},
  author={Singh, Aaditya and Fry, Adam and Perelman, Adam and Tart, Adam and Ganesh, Adi and El-Kishky, Ahmed and McLaughlin, Aidan and Low, Aiden and Ostrow, AJ and Ananthram, Akhila and others},
  journal={arXiv preprint arXiv:2601.03267},
  year={2025}
}

@article{xu2025qwen3,
  title={Qwen3-omni technical report},
  author={Xu, Jin and Guo, Zhifang and Hu, Hangrui and Chu, Yunfei and Wang, Xiong and He, Jinzheng and Wang, Yuxuan and Shi, Xian and He, Ting and Zhu, Xinfa and others},
  journal={arXiv preprint arXiv:2509.17765},
  year={2025}
}

@misc{coreteam2025mimoaudio,
      title={MiMo-Audio: Audio Language Models are Few-Shot Learners}, 
      author={LLM-Core-Team Xiaomi},
      year={2025},
      url={https://github.com/XiaomiMiMo/MiMo-Audio}, 
}

@article{yang2026moss,
  title={Moss-audio technical report},
  author={Yang, Chen and Yu, Chufan and Chen, Hanfu and Zhu, Jie and Chen, Jingqi and Chen, Ke and Wang, Wenxuan and Wang, Yang and Jiang, Yaozhou and Jiang, Yi and others},
  journal={arXiv preprint arXiv:2606.01802},
  year={2026}
}

@inproceedings{ghosh2024gama,
  title={Gama: A large audio-language model with advanced audio understanding and complex reasoning abilities},
  author={Ghosh, Sreyan and Kumar, Sonal and Seth, Ashish and Evuru, Chandra Kiran Reddy and Tyagi, Utkarsh and Sakshi, S and Nieto, Oriol and Duraiswami, Ramani and Manocha, Dinesh},
  booktitle={Proceedings of the 2024 Conference on Empirical Methods in Natural Language Processing},
  pages={6288--6313},
  year={2024}
}

@misc{gemmateam2026gemma4,
      title={Gemma 4 Technical Report},
      author={Gemma Team},
      year={2026},
      eprint={2607.02770},
      archivePrefix={arXiv},
      primaryClass={cs.CL},
      url={https://arxiv.org/abs/2607.02770},
}

@misc{gemma_3n_2025,
    title={Gemma 3n},
    url={https://ai.google.dev/gemma/docs/gemma-3n},
    publisher={Google DeepMind},
    author={Gemma Team},
    year={2025}
}

@inproceedings{gong2024ltu,
  title={Listen, think, and understand},
  author={Gong, Yuan and Luo, Hongyin and Liu, Alexander and Karlinsky, Leonid and Glass, James R},
  booktitle={International Conference on Learning Representations},
  volume={2024},
  pages={18516--18545},
  year={2024}
}

@article{chu2023qwen,
  title={Qwen-audio: Advancing universal audio understanding via unified large-scale audio-language models},
  author={Chu, Yunfei and Xu, Jin and Zhou, Xiaohuan and Yang, Qian and Zhang, Shiliang and Yan, Zhijie and Zhou, Chang and Zhou, Jingren},
  journal={arXiv preprint arXiv:2311.07919},
  year={2023}
}

@article{liu2024audioldm2,
  title={Audioldm 2: Learning holistic audio generation with self-supervised pretraining},
  author={Liu, Haohe and Yuan, Yi and Liu, Xubo and Mei, Xinhao and Kong, Qiuqiang and Tian, Qiao and Wang, Yuping and Wang, Wenwu and Wang, Yuxuan and Plumbley, Mark D},
  journal={IEEE/ACM Transactions on Audio, Speech, and Language Processing},
  volume={32},
  pages={2871--2883},
  year={2024},
  publisher={IEEE}
}

@inproceedings{majumder2024tango2,
  title={Tango 2: Aligning diffusion-based text-to-audio generations through direct preference optimization},
  author={Majumder, Navonil and Hung, Chia-Yu and Ghosal, Deepanway and Hsu, Wei-Ning and Mihalcea, Rada and Poria, Soujanya},
  booktitle={Proceedings of the 32nd ACM International Conference on Multimedia},
  pages={564--572},
  year={2024}
}

@inproceedings{papineni2002bleu,
  title={Bleu: a method for automatic evaluation of machine translation},
  author={Papineni, Kishore and Roukos, Salim and Ward, Todd and Zhu, Wei-Jing},
  booktitle={Proceedings of the 40th annual meeting of the Association for Computational Linguistics},
  pages={311--318},
  year={2002}
}

@inproceedings{lin2004rouge,
  title={Rouge: A package for automatic evaluation of summaries},
  author={Lin, Chin-Yew},
  booktitle={Text summarization branches out},
  pages={74--81},
  year={2004}
}

@inproceedings{banerjee2005meteor,
  title={METEOR: An automatic metric for MT evaluation with improved correlation with human judgments},
  author={Banerjee, Satanjeev and Lavie, Alon},
  booktitle={Proceedings of the acl workshop on intrinsic and extrinsic evaluation measures for machine translation and/or summarization},
  pages={65--72},
  year={2005}
}

@inproceedings{vedantam2015cider,
  author={Vedantam, Ramakrishna and Zitnick, C. Lawrence and Parikh, Devi},
  booktitle={2015 IEEE Conference on Computer Vision and Pattern Recognition (CVPR)}, 
  title={CIDEr: Consensus-based image description evaluation}, 
  year={2015},
  pages={4566-4575},
  doi={10.1109/CVPR.2015.7299087}
}

@inproceedings{zhou2022fense,
  title={Can Audio Captions Be Evaluated With Image Caption Metrics?},
  author={Zhou, Zelin and Zhang, Zhiling and Xu, Xuenan and Xie, Zeyu and Wu, Mengyue and Zhu, Kenny Q.},
  booktitle={2022 IEEE International Conference on Acoustics, Speech and Signal Processing (ICASSP)},
  pages={981--985},
  year={2022},
  doi={10.1109/ICASSP43922.2022.9746427}
}

@inproceedings{wang2024x,
  title={X-ace: Explainable and multi-factor audio captioning evaluation},
  author={Wang, Qian and Gu, Jia-Chen and Ling, Zhen-Hua},
  booktitle={Findings of the Association for Computational Linguistics: ACL 2024},
  pages={12273--12287},
  year={2024}
}

@inproceedings{wu2025claira,
  title={CLAIR A: Leveraging Large Language Models to Judge Audio Captions},
  author={Wu, Tsung-Han and Gonzalez, Joseph E and Darrell, Trevor and Chan, David M},
  booktitle={2025 IEEE Automatic Speech Recognition and Understanding Workshop (ASRU)},
  pages={1--7},
  year={2025},
  organization={IEEE}
}

@inproceedings{elizalde2023clap,
  title={Clap learning audio concepts from natural language supervision},
  author={Elizalde, Benjamin and Deshmukh, Soham and Al Ismail, Mahmoud and Wang, Huaming},
  booktitle={ICASSP 2023-2023 IEEE International Conference on Acoustics, Speech and Signal Processing (ICASSP)},
  pages={1--5},
  year={2023},
  organization={IEEE}
}

@article{xiao2024reference,
  title={A reference-free metric for language-queried audio source separation using contrastive language-audio pretraining},
  author={Xiao, Feiyang and Guan, Jian and Zhu, Qiaoxi and Liu, Xubo and Wang, Wenbo and Qi, Shuhan and Zhang, Kejia and Sun, Jianyuan and Wang, Wenwu},
  journal={arXiv preprint arXiv:2407.04936},
  year={2024}
}

@inproceedings{wu2023laionclap,
  title={Large-scale contrastive language-audio pretraining with feature fusion and keyword-to-caption augmentation},
  author={Wu, Yusong and Chen, Ke and Zhang, Tianyu and Hui, Yuchen and Berg-Kirkpatrick, Taylor and Dubnov, Shlomo},
  booktitle={ICASSP 2023-2023 IEEE International Conference on Acoustics, Speech and Signal Processing (ICASSP)},
  pages={1--5},
  year={2023},
  organization={IEEE}
}

@article{niizumi2025m2d,
  title={M2D-CLAP: Exploring general-purpose audio-language representations beyond CLAP},
  author={Niizumi, Daisuke and Takeuchi, Daiki and Yasuda, Masahiro and Nguyen, Binh Thien and Ohishi, Yasunori and Harada, Noboru},
  journal={IEEE Access},
  year={2025},
  publisher={IEEE}
}

@inproceedings{takano2025human,
  title={Human-clap: Human-perception-based contrastive language-audio pretraining},
  author={Takano, Taisei and Okamoto, Yuki and Kanamori, Yusuke and Saito, Yuki and Nagase, Ryotaro and Saruwatari, Hiroshi},
  booktitle={2025 Asia Pacific Signal and Information Processing Association Annual Summit and Conference (APSIPA ASC)},
  pages={131--136},
  year={2025},
  organization={IEEE}
}

@inproceedings{kim2024prometheus,
  title={Prometheus: Inducing fine-grained evaluation capability in language models},
  author={Kim, Seungone and Shin, Jay and Jang, Joel and Longpre, Shayne and Lee, Hwaran and Yun, Sangdoo and Shin, Ryan and Kim, Sungdong and Thorne, James and Seo, Minjoon and others},
  booktitle={International Conference on Learning Representations},
  volume={2024},
  pages={29927--29962},
  year={2024}
}

@article{zheng2023judging,
  title={Judging llm-as-a-judge with mt-bench and chatbot arena},
  author={Zheng, Lianmin and Chiang, Wei-Lin and Sheng, Ying and Zhuang, Siyuan and Wu, Zhanghao and Zhuang, Yonghao and Lin, Zi and Li, Zhuohan and Li, Dacheng and Xing, Eric and others},
  journal={Advances in neural information processing systems},
  volume={36},
  pages={46595--46623},
  year={2023}
}

@inproceedings{lee2024fleur,
  title={Fleur: An explainable reference-free evaluation metric for image captioning using a large multimodal model},
  author={Lee, Yebin and Park, Imseong and Kang, Myungjoo},
  booktitle={Proceedings of the 62nd Annual Meeting of the Association for Computational Linguistics (Volume 1: Long Papers)},
  pages={3732--3746},
  year={2024}
}

@misc{lee2026cafscore,
      title={CAF-Score: Calibrating CLAP with LALMs for Reference-free Audio Captioning Evaluation}, 
      author={Insung Lee and Taeyoung Jeong and Haejun Yoo and Du-Seong Chang and Myoung-Wan Koo},
      year={2026},
      eprint={2603.19615},
      archivePrefix={arXiv},
      primaryClass={cs.SD},
      url={https://arxiv.org/abs/2603.19615}, 
}

@misc{li2026anyaudiojudge,
      title={AnyAudio-Judge: A Dynamic Rubric-Based Benchmark and Evaluator for Audio Instruction Following}, 
      author={Haitao Li and Tian Tan and Yuguang Yang and Shan Yang and Xie Chen},
      year={2026},
      eprint={2606.03116},
      archivePrefix={arXiv},
      primaryClass={eess.AS},
      url={https://arxiv.org/abs/2606.03116}, 
}

@inproceedings{guo2025brace,
 author = {Guo, Tianyu and Chen, Hongyu and Liang, Hao and Qiang, Meiyi and Zeng, Bohan and Sun, Linzhuang and CUI, Bin and Zhang, Wentao},
 booktitle = {Advances in Neural Information Processing Systems},
 doi = {10.52202/085713-1366},
 editor = {D. Belgrave and C. Zhang and H. Lin and R. Pascanu and P. Koniusz and M. Ghassemi and N. Chen},
 pages = {},
 publisher = {Curran Associates, Inc.},
 title = {BRACE: A Benchmark for Robust Audio Caption Quality Evaluation},
 url = {https://proceedings.neurips.cc/paper_files/paper/2025/file/3a3ec21884760f891752e0661ecc0b0b-Paper-Datasets_and_Benchmarks_Track.pdf},
 volume = {38, Main Conference},
 year = {2025}
}

@article{deshmukh2024pam,
  title={Pam: Prompting audio-language models for audio quality assessment},
  author={Deshmukh, Soham and Alharthi, Dareen and Elizalde, Benjamin and Gamper, Hannes and Ismail, Mahmoud Al and Singh, Rita and Raj, Bhiksha and Wang, Huaming},
  journal={arXiv preprint arXiv:2402.00282},
  year={2024}
}

@inproceedings{kanamori25_interspeech,
  title     = {{RELATE: Subjective evaluation dataset for automatic evaluation of relevance between text and audio }},
  author    = {Yusuke Kanamori and Yuki Okamoto and Taisei Takano and Shinnosuke Takamichi and Yuki Saito and Hiroshi Saruwatari},
  year      = {2025},
  booktitle = {{Interspeech 2025}},
  pages     = {3155--3159},
  doi       = {10.21437/Interspeech.2025-1830},
  issn      = {2958-1796},
}

@inproceedings{sakshi2025mmau,
  title={Mmau: A massive multi-task audio understanding and reasoning benchmark},
  author={Sakshi, Sakshi and Tyagi, Utkarsh and Kumar, Sonal and Seth, Ashish and Selvakumar, Ramaneswaran and Nieto, Oriol and Duraiswami, Ramani and Ghosh, Sreyan and Manocha, Dinesh},
  booktitle={International Conference on Learning Representations},
  volume={2025},
  pages={84929--84964},
  year={2025}
}

@inproceedings{ghosh2024compa,
  title={Compa: Addressing the gap in compositional reasoning in audio-language models},
  author={Ghosh, Sreyan and Seth, Ashish and Kumar, Sonal and Tyagi, Utkarsh and Evuru, Chandra Kiran and Sakshi, S and Nieto, Oriol and Duraiswami, Ramani and Manocha, Dinesh and others},
  booktitle={International Conference on Learning Representations},
  volume={2024},
  pages={15486--15511},
  year={2024}
}

@inproceedings{kim2019audiocaps,
  title={Audiocaps: Generating captions for audios in the wild},
  author={Kim, Chris Dongjoo and Kim, Byeongchang and Lee, Hyunmin and Kim, Gunhee},
  booktitle={Proceedings of the 2019 Conference of the North American Chapter of the Association for Computational Linguistics: Human Language Technologies, Volume 1 (Long and Short Papers)},
  pages={119--132},
  year={2019}
}

@inproceedings{drossos2020clotho,
  title={Clotho: An Audio Captioning Dataset},
  author={Drossos, Konstantinos and Lipping, Samuel and Virtanen, Tuomas},
  booktitle={2020 IEEE International Conference on Acoustics, Speech and Signal Processing (ICASSP)},
  pages={736--740},
  year={2020},
  doi={10.1109/ICASSP40776.2020.9052990}
}

@inproceedings{Jeong2022cochlscene,
  author={Jeong, Il-Young and Park, Jeongsoo},
  booktitle={2022 Asia-Pacific Signal and Information Processing Association Annual Summit and Conference (APSIPA ASC)}, 
  title={CochlScene: Acquisition of acoustic scene data using crowdsourcing}, 
  year={2022},
  pages={17-21},
  doi={10.23919/APSIPAASC55919.2022.9979822}
}

@inproceedings{piczak2015esc,
      title = {{ESC}: {Dataset} for {Environmental Sound Classification}},
      author = {Piczak, Karol J.},
      booktitle = {Proceedings of the 23rd {Annual ACM Conference} on {Multimedia}},
      date = {2015-10-13},
      url = {http://dl.acm.org/citation.cfm?doid=2733373.2806390},
      doi = {10.1145/2733373.2806390},
      location = {{Brisbane, Australia}},
      isbn = {978-1-4503-3459-4},
      publisher = {{ACM Press}},
      year = {2015},
      pages = {1015--1018}
}

@inproceedings{morato2021diversity,
  title={Diversity and bias in audio captioning datasets},
  author={Morato, Irene Martin and Mesaros, Annamaria},
  booktitle={Detection and Classication of Acoustic Scenes and Events},
  pages={90--94},
  year={2021},
  organization={DCASE}
}

@article{fonseca2022FSD50K,
  title={{FSD50K}: an open dataset of human-labeled sound events},
  author={Fonseca, Eduardo and Favory, Xavier and Pons, Jordi and Font, Frederic and Serra, Xavier},
  journal={IEEE/ACM Transactions on Audio, Speech, and Language Processing},
  volume={30},
  pages={829--852},
  year={2022},
  publisher={IEEE}
}

@inproceedings{Mesaros2018AMD,
  title={A multi-device dataset for urban acoustic scene classification},
  author={Annamaria Mesaros and Toni Heittola and Tuomas Virtanen},
  booktitle={Workshop on Detection and Classification of Acoustic Scenes and Events},
  year={2018},
  url={https://api.semanticscholar.org/CorpusID:50785886}
}

@inproceedings{salamon2014urbansound,
  author = {Salamon, Justin and Jacoby, Christopher and Bello, Juan Pablo},
  title = {A Dataset and Taxonomy for Urban Sound Research},
  year = {2014},
  isbn = {9781450330633},
  publisher = {Association for Computing Machinery},
  address = {New York, NY, USA},
  url = {https://doi.org/10.1145/2647868.2655045},
  doi = {10.1145/2647868.2655045},
  booktitle = {Proceedings of the 22nd ACM International Conference on Multimedia},
  pages = {1041–1044}
}

@article{Mei2024WavCaps,
  author={Mei, Xinhao and Meng, Chutong and Liu, Haohe and Kong, Qiuqiang and Ko, Tom and Zhao, Chengqi and Plumbley, Mark D. and Zou, Yuexian and Wang, Wenwu},
  journal={IEEE/ACM Transactions on Audio, Speech, and Language Processing}, 
  title={WavCaps: A ChatGPT-Assisted Weakly-Labelled Audio Captioning Dataset for Audio-Language Multimodal Research}, 
  year={2024},
  volume={32},
  pages={3339-3354},
  doi={10.1109/TASLP.2024.3419446}
}

@inproceedings{Soham2023WavText5k,
  title     = {{Audio Retrieval with WavText5K and CLAP Training}},
  author    = {Soham Deshmukh and Benjamin Elizalde and Huaming Wang},
  year      = {2023},
  booktitle = {{Interspeech 2023}},
  pages     = {2948--2952},
  doi       = {10.21437/Interspeech.2023-1136},
  issn      = {2958-1796},
}

@inproceedings{vyas2026pushing,
  title={Pushing the frontier of audiovisual perception with large-scale multimodal correspondence learning},
  author={Vyas, Apoorv and Chang, Heng-Jui and Yang, Cheng-Fu and Huang, Po-Yao and Gao, Luya and Richter, Julius and Chen, Sanyuan and Le, Matthew and Doll{\'a}r, Piotr and Feichtenhofer, Christoph and others},
  booktitle={Proceedings of the IEEE/CVF Conference on Computer Vision and Pattern Recognition},
  pages={30172--30182},
  year={2026}
}
\bibliographystyle{iclr2027_conference}
\clearpage

\appendix
\section*{Appendix}
\section{Discussion: Fine-Grained Gains and Holistic Evaluation}
\label{sec:human_bias}
\begin{wrapfigure}{r}{0.5\textwidth}
    \centering
    \includegraphics[width=\linewidth]{
        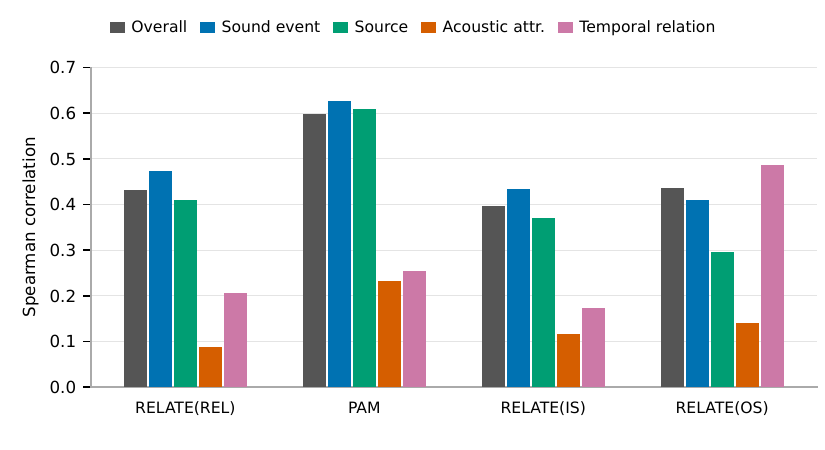
    }
    \caption{
        Spearman correlations between \model{} + LoRA + head outputs
        and mean human ratings across benchmarks.
    }
    \label{fig:human_axis_correlations}
\end{wrapfigure}
\textbf{Component-wise agreement with human judgments.}
Figure~\ref{fig:human_axis_correlations} presents Spearman correlations between the five continuous scores produced by \model{} + LoRA + head and mean human ratings, without metric mixing.
Sound Event achieves the highest correlation on RELATE(REL), PAM, and RELATE(IS), exceeding Overall on all three tasks.
On RELATE(REL), Sound Event reaches 0.474 versus 0.431 for Overall, while Acoustic Attribute and Temporal Relation show lower correlations of 0.087 and 0.207.
On RELATE(OS), Temporal Relation instead leads with 0.487, exceeding both Overall (0.436) and Sound Event (0.410).

\textbf{Fine-grained gains and holistic evaluation.}
On holistic relevance benchmarks such as RELATE(REL) and PAM, the observed correlations suggest greater sensitivity to the identification of sound events and their sources than to acoustic attributes or temporal relations. This uneven sensitivity may partly explain why improvements from component-wise modeling do not consistently translate into higher overall agreement across benchmarks. More importantly, relying solely on holistic relevance scores to guide model development may disproportionately reward improvements in sound event recognition while overlooking progress in acoustic and temporal understanding. Such an evaluation paradigm risks reinforcing existing modeling strengths rather than encouraging balanced progress across multiple dimensions of audio-language understanding.
\par

\clearpage

\section{Dataset Statistics}
\label{sec:appendix_dataset}

\subsection{Audio Sources and Dataset Splits}
\label{sec:appendix_audio_sources}
Table~\ref{tab:dataset_audio_sources} summarizes 11 sources: AudioCaps~\citep{kim2019audiocaps}, Clotho-v2~\citep{drossos2020clotho}, MACS~\citep{morato2021diversity}, WavCaps~\citep{Mei2024WavCaps}, WavText5K~\citep{Soham2023WavText5k}, ESC-50~\citep{piczak2015esc}, FSD50K~\citep{fonseca2022FSD50K}, UrbanSound8K~\citep{salamon2014urbansound}, CochlScene~\citep{Jeong2022cochlscene}, TUT Urban~\citep{Mesaros2018AMD}, and BBC Sound Effects.
The final dataset contains 19,484 unique audios, split by audio ID into 17,536 training and 974 each validation and test audios.
The corresponding sample counts are 104,401, 5,813, and 5,763.
\begin{table}[htbp]
\centering
\small
\caption{Unique audios by source in the final dataset. All is the sum of Train, Valid (validation), and Test. Splits are disjoint by audio ID; each audio ID is counted once.}
\label{tab:dataset_audio_sources}
\begin{tabular*}{0.85\linewidth}{@{\extracolsep{\fill}}lrrrr@{}}
\toprule
Audio source & \multicolumn{4}{c}{Unique audios} \\
\cmidrule(lr){2-5}
 & All & Train & Valid & Test \\
\midrule
AudioCaps & 1,919 & 1,721 & 98 & 100 \\
BBC Sound Effects & 1,769 & 1,588 & 87 & 94 \\
CochlScene & 1,525 & 1,370 & 82 & 73 \\
ESC-50 & 1,564 & 1,407 & 75 & 82 \\
FSD50K & 1,525 & 1,373 & 66 & 86 \\
MACS & 1,906 & 1,717 & 96 & 93 \\
TUT Urban & 1,885 & 1,710 & 86 & 89 \\
UrbanSound8K & 1,938 & 1,749 & 98 & 91 \\
WavCaps & 1,928 & 1,721 & 113 & 94 \\
WavText5K & 1,973 & 1,787 & 95 & 91 \\
Clotho-v2 & 1,552 & 1,393 & 78 & 81 \\
\midrule
\textbf{Total} & \textbf{19,484} & \textbf{17,536} & \textbf{974} & \textbf{974} \\
\bottomrule
\end{tabular*}
\end{table}

\begin{figure}[htbp]
    \centering
    \begin{minipage}[t]{0.49\linewidth}
        \centering
        {\small\textbf{(a)} Caption word count\par}
        \includegraphics[width=\linewidth]{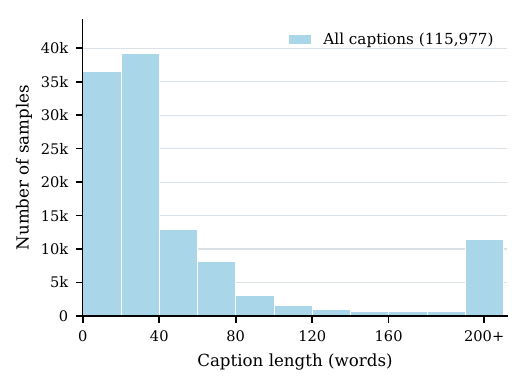}
    \end{minipage}\hfill
    \begin{minipage}[t]{0.49\linewidth}
        \centering
        {\small\textbf{(b)} Audio duration (all splits)\par}
        \includegraphics[width=\linewidth]{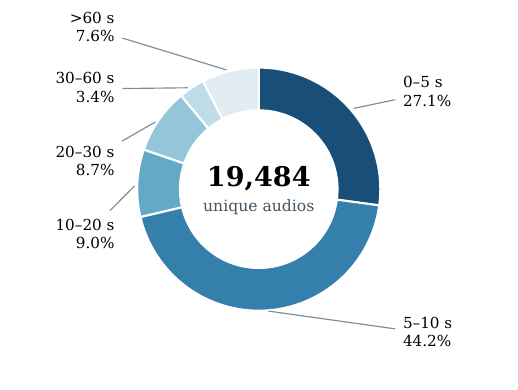}
    \end{minipage}
    \caption{Dataset statistics across all splits. (a) Word count distribution of the 115,977 candidate captions. (b) Duration distribution of the 19,484 unique audio files.}
    \label{fig:dataset_statistics}
\end{figure}

Figure~\ref{fig:dataset_statistics} counts caption lengths per retained sample and original audio-file durations per unique audio ID.
Most captions are short (65.3\% have fewer than 40 words), with a long tail pooled into the 200+ bin (9.8\%).
Most audios are at most 10 seconds long (71.3\%), while 7.6\% exceed 60 seconds.

\FloatBarrier
\clearpage

\subsection{Captioning Systems}
\label{sec:appendix_lalms}
Table~\ref{tab:dataset_lalm_captions} lists 13 captioning systems, including Audio Flamingo~\citep{ghosh2025af2,ghosh2025af3,ghosh2026afnext}, GAMA~\citep{ghosh2024gama}, LTU~\citep{gong2024ltu}, MiMo-Audio~\citep{coreteam2025mimoaudio}, and Gemma~\citep{gemma_3n_2025,gemmateam2026gemma4}.
The retained pool comprises 71,960 original captions, 27,773 shortened variants from five systems, and 16,244 GPT-5-mini perturbations (12,632 hallucination and 3,612 fluency perturbations).
Shortened variants retain their source-system attribution; perturbations are counted separately.
\begin{table}[htbp]
\centering
\small
\setlength{\tabcolsep}{3pt}
\caption{Caption counts by captioning system after filtering. Original and Shortened refer to all splits; All is their sum and is split into Train, Valid (validation), and Test. Shortened captions are attributed to their original captioning system. GPT-5-mini perturbations are counted separately.}
\label{tab:dataset_lalm_captions}
\begin{tabular*}{\linewidth}{@{\extracolsep{\fill}}lrrrrrr@{}}
\toprule
Captioning system & Original & Shortened & All & Train & Valid & Test \\
\midrule
AF2 & 5,556 & 0 & 5,556 & 4,997 & 277 & 282 \\
AF3 & 5,555 & 0 & 5,555 & 5,003 & 285 & 267 \\
AF-Next-Captioner & 5,549 & 5,554 & 11,103 & 9,974 & 584 & 545 \\
AF-Next & 5,555 & 0 & 5,555 & 5,000 & 279 & 276 \\
GAMA & 5,556 & 0 & 5,556 & 5,010 & 268 & 278 \\
Gemini-3-Flash & 5,555 & 5,555 & 11,110 & 10,000 & 543 & 567 \\
Gemma3n & 5,552 & 0 & 5,552 & 5,012 & 285 & 255 \\
Gemma4-12B-IT & 5,540 & 0 & 5,540 & 4,979 & 277 & 284 \\
LTU & 5,552 & 0 & 5,552 & 4,982 & 282 & 288 \\
MiMo-Audio & 5,543 & 5,555 & 11,098 & 10,006 & 530 & 562 \\
MOSS-Audio-8B-Thinking & 5,537 & 0 & 5,537 & 4,985 & 279 & 273 \\
Qwen3-Captioner & 5,530 & 5,555 & 11,085 & 9,940 & 555 & 590 \\
Step-Audio-R1.1 & 5,380 & 5,554 & 10,934 & 9,883 & 535 & 516 \\
\midrule
Original/shortened subtotal & 71,960 & 27,773 & 99,733 & 89,771 & 4,979 & 4,983 \\
Perturbed candidates & -- & -- & 16,244 & 14,630 & 834 & 780 \\
\midrule
\textbf{Total} & -- & -- & \textbf{115,977} & \textbf{104,401} & \textbf{5,813} & \textbf{5,763} \\
\bottomrule
\end{tabular*}
\end{table}

\FloatBarrier
\clearpage

\section{Human Validation of Synthetic Supervision}
\label{sec:appendix_human_validation}

\subsection{Audio-Grounded Reference and Rationale Audit}
We validated synthetic references and GPT-5-mini teacher judgments on 100 audio samples, each evaluated by three annotators listening directly to the audio.
Reference accuracy and completeness were rated independently (Yes/No) and aggregated by majority vote.
Annotators also examined the teacher's \textit{Matched}, \textit{Missing}, and \textit{Incorrect} statements, rating each component-level and Overall rationale as \textit{Valid}, \textit{Uncertain}, or \textit{Invalid}.
Separately, they assigned numerical scores assuming the explanations were correct.

\paragraph{Audit results.}
Table~\ref{tab:human_supervision_audit} shows that 96\% of references are factually accurate, 93\% are complete, and 90\% meet both criteria.
Of the 500 aggregated teacher-rationale judgments (100 samples $\times$ five dimensions), 88.4\% are Valid, 6.2\% Uncertain, and 5.4\% Invalid; Overall rationale validity is 95\%.
Among the ten samples with reference errors or omissions, nine have Valid Overall rationales, with one to three Invalid judgments per component.

\begin{table}[htbp]
\centering
\caption{Human audit of synthetic references and teacher rationales. Reference rates use majority judgments over 100 samples. Component and Overall validity rates use 100 aggregated judgments each; the final three rows pool all 500 rationale judgments.}
\label{tab:human_supervision_audit}
\small
\begin{tabular}{lr}
\toprule
Criterion & Rate (\%) \\
\midrule
\multicolumn{2}{l}{\textit{Synthetic reference quality}} \\
Factual accuracy & 96.0 \\
Completeness & 93.0 \\
Both accurate and complete & 90.0 \\
\midrule
\multicolumn{2}{l}{\textit{Teacher rationale validity}} \\
Sound Event & 90.0 \\
Source & 88.0 \\
Acoustic Attribute & 83.0 \\
Temporal Relation & 86.0 \\
Overall & 95.0 \\
\midrule
\multicolumn{2}{l}{\textit{All component and Overall rationale judgments}} \\
Valid & 88.4 \\
Uncertain & 6.2 \\
Invalid & 5.4 \\
\bottomrule
\end{tabular}
\end{table}

\clearpage

\subsection{Score Agreement}
On the same 100 samples, teacher scores attain Spearman's $\rho=0.672$ with mean human scores, compared with $0.358$--$0.390$ for CLAP-based methods, $0.419$--$0.424$ for CAF-Score variants, and $0.649$ for Audio-Compass (Table~\ref{tab:human_supervision_correlation}).
Because human scores were assigned assuming the explanations were correct, these correlations reflect explanation-conditioned agreement. 

\begin{table}[htbp]
\centering
\caption{Spearman correlation with human mean scores on the 100 audited samples. CAF-Score variants combine Qwen3-Omni-Instruct with the indicated CLAP model.}
\label{tab:human_supervision_correlation}
\small
\begin{tabular}{lr}
\toprule
Evaluator & Spearman $\rho$ \\
\midrule
LAION-CLAP & 0.358 \\
M2D-CLAP & 0.390 \\
Qwen3-Omni-Instruct + LAION-CLAP & 0.419 \\
Qwen3-Omni-Instruct + M2D-CLAP & 0.424 \\
Audio-Compass & 0.649 \\
Teacher labels (GPT-5-mini) & 0.672 \\
\bottomrule
\end{tabular}
\end{table}

\subsection{Pairwise Reference Comparison}
Three annotators compared synthetic references against captions from each of the five constituent models (100 pairs per model).
Across 500 pairs, synthetic references won 322, tied 73, and lost 105, yielding a 75.4\% win rate excluding ties ($W/(W+L)$) and a mean score advantage of $+0.808$ (Table~\ref{tab:human_reference_pairwise}).
A separate comparison with 28 selected human captions (14 AudioCaps and 14 Clotho-v2) yields a 92.6\% win rate and a $+1.560$ score advantage.

\begin{table}[htbp]
\centering
\caption{Human pairwise evaluation of synthetic references. The first block compares the five constituent captioning models; the last row is a separate exploratory comparison with selected human-written captions.}
\label{tab:human_reference_pairwise}
\footnotesize
\setlength{\tabcolsep}{3pt}
\begin{tabular}{lrrrrrr}
\toprule
Comparator & Pairs & W / T / L & \shortstack{Win rate\\(\%)} &
\shortstack{Synthetic ref.\\Mean $\pm$ SD} &
\shortstack{Comparator\\Mean $\pm$ SD} & $\Delta$ \\
\midrule
AF Next & 100 & 73 / 11 / 16 & 82.0 & $3.93\pm0.69$ & $2.84\pm0.86$ & $+1.090$ \\
Gemini 3 Flash & 100 & 61 / 14 / 25 & 70.9 & $3.82\pm0.65$ & $3.31\pm0.86$ & $+0.507$ \\
MOSS Audio 8B & 100 & 68 / 15 / 17 & 80.0 & $3.93\pm0.69$ & $2.70\pm1.10$ & $+1.230$ \\
Qwen3 Omni & 100 & 53 / 22 / 25 & 67.9 & $3.69\pm0.58$ & $3.40\pm0.63$ & $+0.297$ \\
Step Audio R1.1 & 100 & 67 / 11 / 22 & 75.3 & $3.80\pm0.61$ & $2.88\pm0.93$ & $+0.917$ \\
\midrule
Total & 500 & 322 / 73 / 105 & 75.4 & $3.83\pm0.34$ & $3.03\pm0.42$ & $+0.808$ \\
\midrule
Human captions & 28 & 25 / 1 / 2 & 92.6 & $4.05\pm0.49$ & $2.49\pm0.75$ & $+1.560$ \\
\bottomrule
\end{tabular}
\end{table}

\FloatBarrier
\clearpage

\section{Benchmark Construction and Results}
\label{sec:appendix_benchmarks}

\begingroup

\subsection{Compass-Hallucination Construction}
\label{sec:appendix_compass_hallucination}
\begin{figure}[htbp]
\centering
\includegraphics[width=\linewidth]{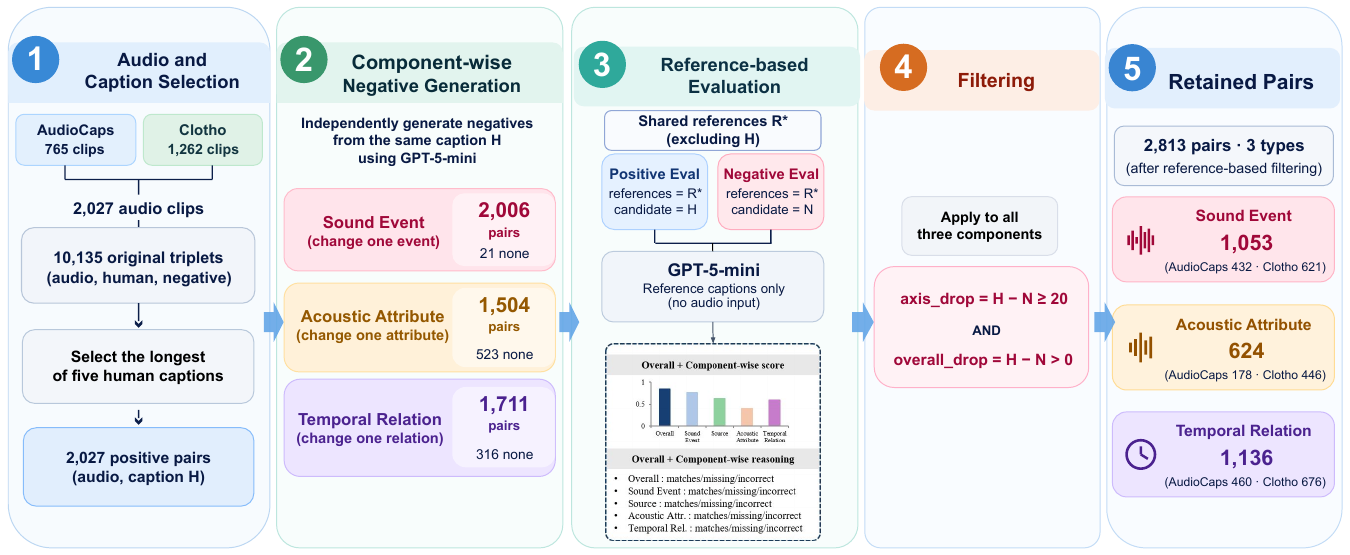}
\caption{Construction pipeline for the three new error types in Compass-Hallucination: Sound Event, Acoustic Attribute, and Temporal Relation. Source pairs are reused from BRACE-Hallucination.}
\label{fig:compass_hallucination_construction}
\end{figure}

\paragraph{Audio and caption selection.}
We use 2,027 audio clips from BRACE-Hallucination (765 AudioCaps and 1,262 Clotho).
For each clip, we select the longest of five human captions as the positive caption $H$; the remaining four captions form the reference set $R^{*}$.
The three new error types share the same positive caption for each clip.

\paragraph{Component-wise negative generation.}
GPT-5-mini independently generates a negative caption $N$ for Sound Event, Acoustic Attribute, and Temporal Relation.
It is instructed to modify only the target component while preserving other semantic information, and to return \texttt{none} if the target component is absent or a valid perturbation is unavailable.
Of 6,081 generation attempts, 860 return \texttt{none}, leaving 5,221 negative captions.

\paragraph{Quality control and final pairs.}
GPT-5-mini independently evaluates $H$ and $N$ against the same reference set $R^{*}$, excluding $H$ and without access to the audio.
It provides component-wise and Overall scores on a 0--100 scale with rationales.
We retain a pair only when the target-component score drop is at least 20 points and the Overall score drop is greater than zero, where each drop is the score of $H$ minus that of $N$.
This yields 2,813 pairs: 1,053 Sound Event, 624 Acoustic Attribute, and 1,136 Temporal Relation.
For Source, we select the original BRACE-Hallucination pair associated with $H$ for each audio.
Excluding one pair with identical captions leaves 2,026 Source pairs (765 AudioCaps and 1,261 Clotho), resulting in \textbf{4,839 pairs across four components}.

\FloatBarrier
\par
\endgroup
\clearpage

\section{Continuous Scoring Heads}
\label{sec:appendix_scoring_heads}

We compare generative \model{} (Raw and FLEUR) with two continuous scoring-head variants.
\textbf{Frozen Audio-Compass + head} trains only the scoring head while keeping the backbone frozen; \textbf{Audio-Compass + LoRA + head} jointly trains the head and LoRA adapters.
Both variants start independently from the same SFT-trained \model{} backbone.

\paragraph{Motivation.}
Autoregressive scoring represents numerical assessments as token sequences and requires sequential decoding.
In generative \model{}, score and rationale tokens receive the same per-token weight in the cross-entropy objective, which does not explicitly minimize numerical score error.
We therefore directly supervise continuous score predictions with mean squared error against teacher scores and evaluate their agreement with human judgments.

\paragraph{Training setup.}
A $2048 \rightarrow 512 \rightarrow 5$ MLP with GELU and a final sigmoid maps {the final-layer hidden state of the last input token} to five scores in $[0,1]$.
Inputs contain only audio and the candidate caption.
Both variants use five-axis MSE, seed 42, one epoch over 104,237 examples (164 exceeding 8,192 tokens are excluded), effective batch size 8, and head learning rate $10^{-4}$.
The LoRA variant uses rank 16, adapter learning rate $10^{-5}$, and scaling factor 32.
Checkpoints minimize MSE on 5,813 validation examples; no ranking loss or FLEUR smoothing is applied to head outputs.

\subsection{Metric Mixing}
\label{sec:head_metric_mixing}

We combine each scoring-head variant with LAION-CLAP, Human-CLAP, or M2D-CLAP:
\begin{equation}
s_{\mathrm{mix}}=\alpha s_{\mathrm{CLAP}}+(1-\alpha)s_{\mathrm{head}}^{(k)},
\qquad \alpha=0.5.
\end{equation}
The same weight is used for all benchmarks. We use the Overall output for BRACE-Main and every error type in Compass-Hallucination; for RELATE and PAM, we compare $k=\mathrm{Overall}$, $k=\mathrm{Sound\ Event}$, $k=\mathrm{Temporal\ Relation}$.
In contrast to CAF-Score's FLEUR-based mixture, the head contribution is its direct continuous prediction.
The weight was chosen after exploratory BRACE-Main comparisons and then fixed across benchmarks such as BRACE~\citep{lee2026cafscore}.
The reported mixtures use fixed output choices and all three CLAP models, without per-benchmark weight tuning.

\clearpage
\begin{table}[!ht]
\centering
\caption{Pairwise accuracy (\%, $\uparrow$) on Compass-Hallucination, using the same pairs and metric as Table~\ref{tab:compass_hallucination_main}. \model{} and the scoring-head variants use only their Overall output for every error type. Metric mixing uses $\alpha=0.5$.}
\label{tab:scoring_head_compass}
\begingroup
\small
\setlength{\tabcolsep}{3pt}
\renewcommand{\arraystretch}{1.12}
\begin{tabularx}{\linewidth}{@{}l*{5}{>{\centering\arraybackslash}X}@{}}
\toprule
Model & Sound & Source & Acoustic & Temporal & Macro \\
& Event & & Attribute & Relation & Avg. \\
\midrule
\multicolumn{6}{c}{\textit{Baselines}} \\
\midrule
Qwen3-Omni-Instruct + MS-CLAP & 92.69 & 96.54 & 78.85 & 60.12 & 82.05 \\
Qwen3-Omni-Instruct & 90.60 & \textbf{97.78} & 76.28 & 74.91 & 84.89 \\
Qwen3-Omni-Instruct + M2D-CLAP & \textbf{93.92} & \underline{96.99} & 77.08 & 75.00 & 85.75 \\
\midrule
\multicolumn{6}{c}{\textit{Overall output}} \\
\midrule
\model{} (Raw) & 85.66 & 90.62 & 69.87 & 67.96 & 78.53 \\
\model{} (FLEUR) & 91.36 & 96.54 & 81.25 & 79.93 & 87.27 \\
\midrule
\multicolumn{6}{c}{\textit{Scoring head variants}} \\
\midrule
Frozen Audio-Compass + head & 91.07 & 95.56 & 78.85 & 76.85 & 85.58 \\
Audio-Compass + LoRA + head & 90.22 & 96.35 & 79.97 & 82.92 & 87.36 \\
\midrule
\multicolumn{6}{c}{\textit{Metric Mixing ($\alpha=0.5$; Overall score)}} \\
\midrule
\rowcolor{black!6}
\multicolumn{6}{l}{\textit{Frozen Audio-Compass + head}} \\
\quad + LAION-CLAP & 92.40 & 96.00 & 79.65 & 78.43 & 86.62 \\
\quad + Human-CLAP & 93.16 & 95.01 & 80.77 & 80.19 & 87.29 \\
\quad + M2D-CLAP & \underline{93.54} & 96.05 & 79.81 & 76.76 & 86.54 \\
\rowcolor{black!6}
\multicolumn{6}{l}{\textit{Audio-Compass + LoRA + head}} \\
\quad + LAION-CLAP & 91.45 & 96.30 & \underline{82.53} & 82.22 & 88.13 \\
\quad + Human-CLAP & 91.83 & 94.77 & \textbf{84.13} & \textbf{84.51} & \textbf{88.81} \\
\quad + M2D-CLAP & 92.12 & 96.35 & 82.21 & \underline{83.63} & \underline{88.58} \\
\bottomrule
\end{tabularx}
\par\vspace{3pt}
\endgroup
\end{table}

\FloatBarrier

\paragraph{Compass-Hallucination.}
Without mixing, Audio-Compass + LoRA + head attains 87.36\% macro accuracy, close to generative \model{} (FLEUR; 87.27\%) and above Frozen Audio-Compass + head (85.58\%).
Human-CLAP gives the highest mixed macro accuracy for both variants: 87.29\% for Frozen and 88.81\% for LoRA.
For LoRA, this is a 1.45-point gain over the head alone and a 1.54-point gain over FLEUR.
Its Acoustic Attribute and Temporal Relation accuracies rise to 84.13\% and 84.51\%, respectively, while Source accuracy decreases from 96.35\% to 94.77\%.
Thus, the macro improvement does not imply uniform gains across error types.

\clearpage
\begin{table}[!ht]
\centering
\caption{Pairwise accuracy (\%, $\uparrow$) on BRACE-Main, with the same breakdown as Table~\ref{tab:main_table}. \model{} and the scoring-head variants use only their Overall output. Metric mixing uses $\alpha=0.5$.}
\label{tab:scoring_head_brace}
\begingroup
\footnotesize
\setlength{\tabcolsep}{2pt}
\renewcommand{\arraystretch}{1.12}
\begin{tabularx}{\linewidth}{@{}l*{9}{>{\centering\arraybackslash}X}@{}}
\toprule
\multirow{2}{*}{Model} & \multicolumn{4}{c}{AudioCaps} & \multicolumn{4}{c}{Clotho} & \multirow{2}{*}{Overall} \\
\cmidrule(lr){2-5}\cmidrule(lr){6-9}
& HH & HM & MM & Total & HH & HM & MM & Total & \\
\midrule
\multicolumn{10}{c}{\textit{Baselines}} \\
\midrule
CAF-Score (MS) & 64.03 & 60.67 & 63.99 & 62.71 & 67.66 & \textbf{79.17} & 70.07 & \underline{73.21} & 68.39 \\
LAION-CLAP & 63.31 & 77.30 & 65.42 & 69.78 & 59.28 & 75.64 & 65.63 & 68.62 & 69.15 \\
CAF-Score (M2D) & \underline{67.63} & 86.97 & 67.91 & 75.28 & 70.66 & 77.80 & 66.52 & 71.28 & 73.11 \\
\midrule
\multicolumn{10}{c}{\textit{Audio-Compass}} \\
\midrule
\model{} (Raw) & 53.24 & 79.33 & 60.78 & 67.07 & 65.87 & 63.85 & 61.19 & 62.77 & 64.74 \\
\model{} (FLEUR) & 58.99 & 82.92 & 67.56 & 72.49 & 70.06 & 70.92 & 69.48 & 70.10 & 71.19 \\
\midrule
\multicolumn{10}{c}{\textit{Scoring head variants}} \\
\midrule
Frozen Audio-Compass + head & 59.71 & 79.78 & 66.31 & 70.74 & 71.26 & 73.48 & 69.04 & 70.98 & 70.87 \\
Audio-Compass + LoRA + head & 61.15 & 82.70 & 68.98 & 73.36 & \textbf{74.25} & 72.89 & 69.93 & 71.58 & 72.40 \\
\midrule
\multicolumn{10}{c}{\textit{Metric Mixing ($\alpha=0.5$; Overall output)}} \\
\midrule
\rowcolor{black!6}
\multicolumn{10}{l}{\textit{Frozen Audio-Compass + head}} \\
\quad + LAION-CLAP & \textbf{69.78} & \underline{89.44} & \textbf{70.77} & \underline{77.90} & 70.06 & \underline{78.19} & 69.33 & 72.76 & \textbf{75.12} \\
\quad + Human-CLAP & 61.15 & 78.65 & 67.74 & 71.18 & 68.26 & 77.60 & 69.78 & 72.54 & 71.92 \\
\quad + M2D-CLAP & 62.59 & 82.70 & 66.49 & 72.31 & 71.26 & 75.05 & \underline{70.67} & 72.39 & 72.36 \\
\rowcolor{black!6}
\multicolumn{10}{l}{\textit{Audio-Compass + LoRA + head}} \\
\quad + LAION-CLAP & \textbf{69.78} & \textbf{91.24} & \underline{69.70} & \textbf{78.08} & 70.06 & 75.64 & 70.22 & 72.24 & \underline{74.92} \\
\quad + Human-CLAP & 64.03 & 81.57 & 68.63 & 73.10 & 70.06 & 77.41 & \textbf{71.70} & \textbf{73.65} & 73.40 \\
\quad + M2D-CLAP & 61.15 & 85.39 & 69.34 & 74.59 & \underline{73.05} & 73.28 & 69.93 & 71.58 & 72.96 \\
\bottomrule
\end{tabularx}
\par\vspace{3pt}
\endgroup
\end{table}

\FloatBarrier

\paragraph{BRACE-Main.}
Audio-Compass + LoRA + head reaches 72.40\% without mixing, compared with 70.87\% for Frozen and 71.19\% for generative \model{} (FLEUR).
At fixed $\alpha=0.5$, LAION-CLAP gives the highest overall accuracy among the tested mixtures for both variants: 75.12\% for Frozen and 74.92\% for LoRA.
These correspond to gains of 4.25 and 2.52 percentage points over the respective heads alone.
The mixed Frozen variant slightly exceeds the mixed LoRA variant despite its lower standalone accuracy.
Because the mixing weight was informed by BRACE-Main exploration, these results should not be interpreted as an independently selected test configuration.

\paragraph{RELATE and PAM.}
Table~\ref{tab:scoring_head_correlations} compares both head outputs under the same mixing rule.
For both variants and all three CLAP models, Sound Event gives higher REL, IS, and PAM correlations than Overall.
With Human-CLAP, Frozen reaches 0.541/0.492 on REL/IS, compared with 0.506/0.462 using Overall; LoRA reaches 0.539/0.492, compared with 0.512/0.472.
On PAM, LoRA's Sound Event + Human-CLAP mixture reaches 0.685, the highest among the tested combinations, versus 0.654 using Overall.
{Among the Overall and Sound Event mixtures in Table~\ref{tab:scoring_head_correlations}, LoRA's highest OS correlation is 0.470 with Overall + M2D-CLAP. Its Temporal Relation output reaches 0.487 alone and 0.521 with M2D-CLAP (Table~\ref{tab:relate_pam_axis_wise}).}

\clearpage
\begin{table}[!ht]
\centering
\caption{Spearman correlation (SRCC, $\uparrow$) on RELATE and PAM. Reference-free baselines from Table~\ref{tab:relate_pam_srcc} are followed by all five outputs of generative \model{} and the scoring-head variants. Metric mixing compares the Overall and Sound Event head outputs with $\alpha=0.5$.}
\label{tab:scoring_head_correlations}
\begingroup
\footnotesize
\setlength{\tabcolsep}{3pt}
\renewcommand{\arraystretch}{1.04}
\begin{tabularx}{\linewidth}{@{}l*{4}{>{\centering\arraybackslash}X}@{}}
\toprule
\multirow{2}{*}{Model / output axis} & \multicolumn{3}{c}{RELATE} & PAM \\
\cmidrule(lr){2-4}\cmidrule(lr){5-5}
& REL & IS & OS & REL \\
\midrule
\rowcolor{black!6}
\multicolumn{5}{l}{\textit{Baselines}} \\
AnyAudio-Judge & 0.381 & 0.398 & 0.365 & 0.601 \\
PE-A-Frame & 0.473 & 0.431 & 0.304 & 0.380 \\
\multicolumn{5}{l}{Qwen3-Omni-Instruct (FLEUR)} \\
\quad + M2D-CLAP & 0.520 & 0.447 & 0.436 & 0.606 \\
\midrule
\rowcolor{black!6}
\multicolumn{5}{l}{\textit{\model{} (Raw)}} \\
Overall & 0.428 & 0.378 & 0.404 & 0.636 \\
Sound Event & 0.450 & 0.407 & 0.358 & 0.603 \\
Source & 0.342 & 0.285 & 0.238 & 0.565 \\
Acoustic Attribute & 0.029 & 0.071 & 0.102 & 0.172 \\
Temporal Relation & 0.178 & 0.133 & 0.370 & 0.280 \\
\midrule
\rowcolor{black!6}
\multicolumn{5}{l}{\textit{\model{} (FLEUR)}} \\
Overall & 0.408 & 0.365 & 0.402 & 0.628 \\
Sound Event & 0.454 & 0.406 & 0.359 & 0.616 \\
Source & 0.347 & 0.295 & 0.249 & 0.575 \\
Acoustic Attribute & 0.058 & 0.086 & 0.117 & 0.209 \\
Temporal Relation & 0.192 & 0.140 & 0.380 & 0.302 \\
\midrule
\multicolumn{5}{c}{\textit{Scoring head variants}} \\
\midrule
\rowcolor{black!6}
\multicolumn{5}{l}{\textit{Frozen Audio-Compass + head}} \\
Overall & 0.417 & 0.378 & 0.412 & 0.595 \\
Sound Event & 0.485 & 0.437 & 0.419 & 0.614 \\
Source & 0.466 & 0.411 & 0.329 & 0.662 \\
Acoustic Attribute & 0.061 & 0.075 & 0.148 & 0.194 \\
Temporal Relation & 0.147 & 0.142 & 0.403 & 0.305 \\
\midrule
\rowcolor{black!6}
\multicolumn{5}{l}{\textit{Audio-Compass + LoRA + head}} \\
Overall & 0.431 & 0.396 & 0.436 & 0.598 \\
Sound Event & 0.474 & 0.433 & 0.410 & 0.627 \\
Source & 0.409 & 0.371 & 0.297 & 0.608 \\
Acoustic Attribute & 0.087 & 0.115 & 0.140 & 0.233 \\
Temporal Relation & 0.207 & 0.173 & \textbf{0.487} & 0.253 \\
\midrule
\multicolumn{5}{c}{\textit{Metric Mixing ($\alpha=0.5$)}} \\
\midrule
\rowcolor{black!6}
\multicolumn{5}{l}{\textit{Frozen Audio-Compass + head (overall score)}} \\
\quad + LAION-CLAP & 0.478 & 0.436 & 0.395 & 0.648 \\
\quad + Human-CLAP & 0.506 & 0.462 & 0.378 & 0.657 \\
\quad + M2D-CLAP & 0.482 & 0.428 & 0.451 & 0.664 \\
\rowcolor{black!6}
\multicolumn{5}{l}{\textit{Frozen Audio-Compass + head (sound event score)}} \\
\quad + LAION-CLAP & 0.523 & \underline{0.476} & 0.411 & 0.675 \\
\quad + Human-CLAP & \textbf{0.541} & \textbf{0.492} & 0.396 & 0.675 \\
\quad + M2D-CLAP & 0.531 & 0.471 & 0.451 & 0.670 \\
\rowcolor{black!6}
\multicolumn{5}{l}{\textit{Audio-Compass + LoRA + head (overall score)}} \\
\quad + LAION-CLAP & 0.482 & 0.442 & 0.413 & 0.642 \\
\quad + Human-CLAP & 0.512 & 0.472 & 0.397 & 0.654 \\
\quad + M2D-CLAP & 0.484 & 0.439 & \underline{0.470} & 0.664 \\
\rowcolor{black!6}
\multicolumn{5}{l}{\textit{Audio-Compass + LoRA + head (sound event score)}} \\
\quad + LAION-CLAP & 0.509 & 0.466 & 0.406 & 0.672 \\
\quad + Human-CLAP & \underline{0.539} & \textbf{0.492} & 0.394 & \textbf{0.685} \\
\quad + M2D-CLAP & 0.515 & 0.465 & 0.445 & \underline{0.677} \\
\bottomrule
\end{tabularx}
\par\vspace{3pt}
\begin{minipage}{\linewidth}\footnotesize
Baseline rows are ordered by RELATE(REL) SRCC. Bold and underlined values mark the best and second-best distinct values per column across all rows.
\end{minipage}
\endgroup
\end{table}

\FloatBarrier
\clearpage

\begingroup

\section{Data Overlap Audit}
\label{sec:appendix_data_overlap}

Table~\ref{tab:data_overlap_audit} reports the overlap between the \dataset{} training split and six benchmark settings.

\paragraph{Dataset splits.}
For datasets with official splits, including AudioCaps, Clotho-v2, FSD50K, CochlScene, and TUT Urban, we used only their official training splits (the development split for Clotho-v2).
The train/validation/test partitions of \dataset{} are separate internal splits by audio ID.
However, even when these official splits are respected, the same original recordings may appear in external benchmarks through other source datasets.
Thus, overlap can arise from cross-dataset reuse and benchmark composition, rather than from including official held-out splits in training.

\paragraph{Audit criteria.}
We define exact audio overlap as cases where both the original recording ID and audio duration match, verified against official source interval metadata.
The denominator is the number of real audio clips in each benchmark.
For caption overlap, we normalize capitalization, punctuation, and whitespace, using the number of unique normalized benchmark captions as the denominator.

\begin{table}[htbp]
\centering
\caption{Exact audio clip and normalized caption overlap between the Compass-105k training split and external benchmarks.}
\label{tab:data_overlap_audit}
\small
\setlength{\tabcolsep}{6pt}
\begin{tabular*}{\linewidth}{@{\extracolsep{\fill}}lcc@{}}
\toprule
Benchmark & Exact audio clip overlap & Normalized caption overlap (\%) \\
\midrule
RELATE-REL & 2 / 437 (0.46\%) & 2.09--2.32 \\
RELATE-IS & 2 / 778 (0.26\%) & 1.94--2.07 \\
RELATE-OS & 0 / 395 (0.00\%) & 0.00 \\
BRACE-Main & 3 / 575 (0.52\%) & 0.82--0.85 \\
BRACE-Hallucination & 4 / 2,027 (0.20\%) & 0.25--0.27 \\
BRACE-Long & 0 / 129 (0.00\%) & 0.00 \\
PAM & 0 / 100 (0.00\%) & 3.03--4.04 \\
\bottomrule
\end{tabular*}
\end{table}

\paragraph{Overlap findings.}
Exact audio overlap is detected in four benchmark settings, with relatively small proportions (0.20--0.52\%), while no exact overlap is found in RELATE-OS or PAM.
These findings indicate that the training data are not entirely disjoint from external benchmarks, despite adherence to official source dataset splits.
However, matching caption text alone does not necessarily indicate audio leakage.
For example, the caption \textit{A woman is speaking} occurs for audio clips with different original recording IDs.
\FloatBarrier
\par
\endgroup
\clearpage

\section{Data Construction Prompts and Training Format}
\label{sec:appendix_formats}

\subsection{Data Construction Prompts}
\label{sec:appendix_construction}
Figure~\ref{fig:synthetic_anchor_generation} consolidates five model descriptions into short, medium, and long references, prioritizing consensus and resolving conflicts conservatively.
Using these textual references, GPT-5-mini evaluates four semantic components following X-ACE~\citep{wang2024x} and assigns an overall score (Figure~\ref{fig:candidate_caption_evaluation}).
Component reasoning identifies matches, omissions, and hallucinations before assigning 0--100 scores; fluency penalties affect only the overall score.
Teacher judgments depend on the quality of reference captions.

The caption-shortening template (Figure~\ref{fig:caption_shortening}) is shared by all five source systems and targets 12--30 words, allowing up to 40 when needed to preserve temporal or acoustic details.
Figures~\ref{fig:perturbation_sound_event}--\ref{fig:perturbation_temporal_relation} provide the four semantic perturbation templates.
Figure~\ref{fig:perturbation_data_corruption} provides the shared data-corruption template, including all six instructions and examples.
The placeholders are filled with the selected caption and, for data corruption, the selected instruction.

\begin{figure*}[!htbp]
\centering
\begin{tcolorbox}[colframe=black,colback=gray!10,arc=5mm,
title={High-Quality Reference Caption Generation Prompt},fonttitle=\bfseries,
left=2mm,right=2mm,top=1mm,bottom=1mm,boxrule=0.5pt]
\scriptsize
\raggedright
\setlength{\parindent}{0pt}
\setlength{\parskip}{0pt}
{\leftskip=0.0em\relax\noindent Generate high-quality regenerated golden captions for ONE audio clip using only the provided model-generated captions.\par}
\vspace{2pt}
{\leftskip=0.0em\relax\noindent \textbf{Your output must contain 3 length variants built from the same supported fact pool:}\par}
{\leftskip=0.0em\relax\noindent - gold\_short (1-2 sentences)\par}
{\leftskip=0.0em\relax\noindent - gold\_mid (2-4 sentences)\par}
{\leftskip=0.0em\relax\noindent - gold\_long (4-7 sentences or one coherent paragraph)\par}
\vspace{2pt}
{\leftskip=0.0em\relax\noindent \textbf{Core policy:}\par}
{\leftskip=0.0em\relax\noindent - The model captions are the only evidence for the audio content.\par}
{\leftskip=0.0em\relax\noindent - Do not invent unsupported details.\par}
{\leftskip=0.0em\relax\noindent - Prefer consensus, but preserve salient details when they are clear and not contradicted.\par}
{\leftskip=0.0em\relax\noindent - Resolve conflicts conservatively by choosing a less specific description.\par}
\vspace{2pt}
{\leftskip=0.0em\relax\noindent \textbf{Input schema (single clip JSON):}\par}
\begin{verbatim}
{
  "audio_id": "...",
  "sound": "...",
  "model_captions": {
    "af_next_captioner": "...",
    "gemini_3_flash_preview": "...",
    "qwen3_omni_captioner": "...",
    "moss_audio_8b_thinking": "...",
    "step_audio_r1_1": "..."
  }
}
\end{verbatim}
\vspace{2pt}
{\leftskip=0.0em\relax\noindent \textbf{Model guidance:}\par}
{\leftskip=0.0em\relax\noindent - Timestamp-aware models: af\_next\_captioner, moss\_audio\_8b\_thinking.\par}
{\leftskip=0.9em\relax\noindent Use them for possible event order, timing, repetition, and transitions when the caption actually contains those details.\par}
{\leftskip=0.0em\relax\noindent - Global description models: gemini\_3\_flash\_preview, qwen3\_omni\_captioner, step\_audio\_r1\_1.\par}
{\leftskip=0.9em\relax\noindent Use them for overall scene, ambience, and natural phrasing.\par}
{\leftskip=0.0em\relax\noindent - Do not assume any model is always correct.\par}
\vspace{2pt}
{\leftskip=0.0em\relax\noindent \textbf{What to capture:}\par}
{\leftskip=0.0em\relax\noindent - Main sound events, sources, and actions.\par}
{\leftskip=0.0em\relax\noindent - Acoustic attributes such as loudness, pitch, sharpness, muffling, or reverberation.\par}
{\leftskip=0.0em\relax\noindent - Temporal structure such as sequence, repetition, continuity, interruption, or fading.\par}
{\leftskip=0.0em\relax\noindent - Spatial cues such as nearby, distant, approaching, or moving.\par}
{\leftskip=0.0em\relax\noindent - Scene context such as indoor/outdoor setting, ambience, background noise, and acoustic space.\par}
{\leftskip=0.0em\relax\noindent - Layering, including foreground versus background sounds and overlapping events.\par}
\vspace{2pt}
{\leftskip=0.0em\relax\noindent \textbf{Regeneration rules:}\par}
{\leftskip=0.0em\relax\noindent 1. Prioritize consensus. Events or details mentioned by multiple models are more reliable.\par}
{\leftskip=0.0em\relax\noindent 2. Resolve conflicts conservatively. Examples: "truck" vs "car" to "vehicle"; "man" vs "person" to "person"; "shouting" vs "speaking" to "human voice" or "speech."\par}
{\leftskip=0.0em\relax\noindent 3. Avoid unreliable speech transcription. Do not include exact spoken words unless the same transcription is clearly supported by multiple captions and not contradicted. Otherwise, describe speech generally.\par}
{\leftskip=0.0em\relax\noindent 4. Avoid unsupported specificity. Do not add exact objects, locations, identities, emotions, causes, or actions unless clearly supported.\par}
{\leftskip=0.0em\relax\noindent 5. Preserve salient details. Keep important sound events, temporal order, repetition, background ambience, acoustic properties, and foreground/background relationships.\par}
{\leftskip=0.0em\relax\noindent 6. Write naturally. The output should be fluent natural-language audio captions, not a checklist or annotation table.\par}
\vspace{2pt}
{\leftskip=0.0em\relax\noindent \textbf{Length-specific output rules:}\par}
{\leftskip=0.0em\relax\noindent \textbf{- gold\_short:}\par}
{\leftskip=0.9em\relax\noindent - 1-2 sentences\par}
{\leftskip=0.9em\relax\noindent - strongly compressed\par}
{\leftskip=0.9em\relax\noindent - focus on the most salient foreground sounds and at most one background layer\par}
{\leftskip=0.0em\relax\noindent \textbf{- gold\_mid:}\par}
{\leftskip=0.9em\relax\noindent - 2-4 sentences\par}
{\leftskip=0.9em\relax\noindent - include the main sound events, important ambience, and clear relationships\par}
{\leftskip=0.0em\relax\noindent \textbf{- gold\_long:}\par}
{\leftskip=0.9em\relax\noindent - 4-7 sentences or one coherent paragraph\par}
{\leftskip=0.9em\relax\noindent - richer but still evidence-grounded\par}
{\leftskip=0.9em\relax\noindent - no unsupported speculation and no duplicate listing\par}
\vspace{2pt}
{\leftskip=0.0em\relax\noindent \textbf{Output format (strict JSON only, no extra keys, no markdown):}\par}
\begin{verbatim}
{
  "audio_id": "...",
  "gold_short": "...",
  "gold_mid": "...",
  "gold_long": "..."
}
\end{verbatim}
\vspace{2pt}
{\leftskip=0.0em\relax\noindent \textbf{Input JSON:}\par}
\noindent\texttt{\{\{INPUT\_JSON\}\}}\par
\end{tcolorbox}
\caption{Prompt used to generate synthetic high-quality reference captions variants.}
\label{fig:synthetic_anchor_generation}
\end{figure*}

\begin{figure*}[p]
\centering
\begin{tcolorbox}[colframe=black,colback=gray!10,arc=5mm,
title={Candidate Caption Evaluation Prompt},fonttitle=\bfseries,
left=2mm,right=2mm,top=1mm,bottom=1mm,boxrule=0.5pt]
\scriptsize
\raggedright
\setlength{\parindent}{0pt}
\setlength{\parskip}{0pt}
{\leftskip=0.0em\relax\noindent You are an expert evaluator for Audio Captioning. Treat the reference caption set as a perfect description of the audio. Then evaluate how well the candidate caption aligns with it.\par}
\vspace{2pt}
{\leftskip=0.0em\relax\noindent \textbf{You MUST evaluate the captions across FOUR distinct components:}\par}
{\leftskip=0.0em\relax\noindent 1. Sound Event: What sound events occur (e.g., siren, speech, footsteps, horning, barking)\par}
{\leftskip=0.0em\relax\noindent 2. Source: Who or what produces the sound (e.g., ambulance, man, woman, vehicle, dog)\par}
{\leftskip=0.0em\relax\noindent 3. Acoustic Attribute: Auditory characteristics of sound. How sound is perceived by humans (e.g., loud, high-pitched, continuous, playful, clear)\par}
{\leftskip=0.0em\relax\noindent 4. Temporal Relation: Timing and relationships between sound events (e.g., before, after, during, simultaneously, overlapping, background, foreground)\par}
\vspace{2pt}
{\leftskip=0.0em\relax\noindent \texttt{---}\par}
{\leftskip=0.0em\relax\noindent \textbf{Evaluation Instructions:}\par}
{\leftskip=0.0em\relax\noindent - Evaluate EACH component independently.\par}
{\leftskip=0.0em\relax\noindent \textbf{- For each component:}\par}
{\leftskip=1.8em\relax\noindent \textbf{- First, write the reasoning by explicitly identifying:}\par}
{\leftskip=3.6em\relax\noindent - what matches between candidate and reference\par}
{\leftskip=3.6em\relax\noindent - what is missing\par}
{\leftskip=3.6em\relax\noindent - what is incorrect or hallucinated\par}
{\leftskip=1.8em\relax\noindent - Then, assign an integer score from 0 to 100 based strictly on that reasoning.\par}
{\leftskip=1.8em\relax\noindent - The score MUST be a direct consequence of the reasoning.\par}
{\leftskip=1.8em\relax\noindent - Do NOT assign a score before completing the reasoning.\par}
{\leftskip=0.0em\relax\noindent - Do not assign scores heuristically without explicit comparison to the reference caption set.\par}
{\leftskip=0.0em\relax\noindent - Use the full 0-100 range when justified. Do not collapse scores into a few coarse bins such as only 0, 25, 50, 75, 100.\par}
{\leftskip=0.0em\relax\noindent - A score of 100 means near-perfect alignment with the reference for that component.\par}
{\leftskip=0.0em\relax\noindent - A score of 0 means the component is entirely incorrect, missing, or incompatible with the reference.\par}
{\leftskip=0.0em\relax\noindent \textbf{- After evaluating all four components:}\par}
{\leftskip=1.8em\relax\noindent - Provide an overall reasoning and score that reflects the component-level evaluations\par}
{\leftskip=0.0em\relax\noindent \textbf{- Fluency Penalty (applies ONLY to overall score):}\par}
{\leftskip=1.8em\relax\noindent - Reduce the overall score if the candidate contains severe repetition loops or broken/unfinished sentences that harm interpretability.\par}
{\leftskip=1.8em\relax\noindent - This penalty MUST NOT affect the four component scores.\par}
\vspace{2pt}
{\leftskip=0.0em\relax\noindent \texttt{---}\par}
{\leftskip=0.0em\relax\noindent \textbf{Candidate set:}\par}
\noindent\texttt{\{candidate\_statements\}}\par
\vspace{2pt}
{\leftskip=0.0em\relax\noindent \textbf{Reference set:}\par}
\noindent\texttt{\{target\_statements\}}\par
\vspace{2pt}
{\leftskip=0.0em\relax\noindent \texttt{---}\par}
{\leftskip=0.0em\relax\noindent \textbf{Output format (STRICT JSON):}\par}
\vspace{2pt}
\begin{verbatim}
{
  "sound_event": {"reason": "...", "score": 0},
  "source": {"reason": "...", "score": 0},
  "acoustic_attribute": {"reason": "...", "score": 0},
  "temporal_relation": {"reason": "...", "score": 0},
  "overall_reason": "...",
  "overall_score": 0
}
\end{verbatim}
\end{tcolorbox}
\caption{Prompt used to evaluate candidate captions against synthetic anchor captions across four components and assign an overall score.}
\label{fig:candidate_caption_evaluation}
\end{figure*}

\begin{figure*}[p]
\centering
\begin{tcolorbox}[colframe=black,colback=gray!10,arc=5mm,
title={Caption Shortening Prompt},fonttitle=\bfseries,
left=2mm,right=2mm,top=1mm,bottom=1mm,boxrule=0.5pt]
\footnotesize\raggedright
\setlength{\parindent}{0pt}\setlength{\parskip}{0pt}
\noindent \textbf{System\_prompt} :\par
\noindent You rewrite audio captions. Shorten verbose captions while preserving sound events, sources, acoustic attributes, and temporal relations. Do not add events, infer new sources, or drop important audible details. Return only the requested JSON.\par
\vspace{2pt}
\noindent \textbf{User\_prompt} :\par
\noindent Original caption:\par
\noindent \{caption\}\par
\vspace{2pt}
\noindent Rewrite it as one concise English audio caption. Aim for 12-30 words; use up to 40 words only if needed to preserve key temporal or acoustic details.\par
\vspace{4pt}
\noindent\textbf{Structured output schema (API setting):}\par
{\scriptsize
\begin{verbatim}
{
  "type": "object",
  "properties": {
    "short_caption": {
      "type": "string",
      "description":
        "A concise audio caption preserving the original sound meaning."
    }
  },
  "required": ["short_caption"],
  "additionalProperties": false
}
\end{verbatim}
}
\noindent Format: \texttt{json\_schema};
name: \texttt{short\_audio\_caption}; strict: \texttt{true}.\par
\end{tcolorbox}
\caption{Prompt shared by all five source systems for shortening verbose captions, with the structured output schema supplied separately through the API.}
\label{fig:caption_shortening}
\end{figure*}

\begin{figure*}[p]
\centering
\begin{tcolorbox}[colframe=black,colback=gray!10,arc=5mm,
title={Sound Event Perturbation Prompt},fonttitle=\bfseries,
left=2mm,right=2mm,top=1mm,bottom=1mm,boxrule=0.5pt]
\footnotesize\raggedright
\setlength{\parindent}{0pt}\setlength{\parskip}{0pt}
\noindent \textbf{System\_prompt} :\par
\noindent You are a hallucination caption generator who can rewrite the caption into a\par
\noindent hallucinated caption that sounds plausible but is factually incorrect.\par
\noindent \textbf{User\_prompt} :\par
\noindent You are given an audio caption. Your task is to modify only one Sound Event in the caption.\par
\noindent First, identify the Sound Events described in the caption. Replace exactly one existing Sound Event with a different Sound Event.\par
\noindent The modified caption must satisfy the following criteria:\par
\noindent 1. Preserve all information except the selected Sound Event, including:\par
\noindent - Sources: who or what produces each sound\par
\noindent - Acoustic Attributes: auditory characteristics such as loudness, pitch, continuity, or clarity\par
\noindent - Temporal Relations: ordering, overlap, simultaneity, foreground/background, or other timing relationships between sound events\par
\noindent 2. The replacement Sound Event must be significantly different from the original Sound Event.\par
\noindent 3. The replacement must remain plausible for the same Source. Do not create an obvious semantic or physical contradiction.\par
\noindent 4. Modify exactly one Sound Event. Do not add or remove sound events.\par
\noindent 5. If no plausible but semantically distinct Sound Event replacement can be made while preserving the other information, return none.\par
\noindent 6. Do not use near-synonyms or minor wording changes as replacements. If the best available replacement is only a near-synonym, return none.\par
\noindent ---\par
\noindent Example 1:\par
\noindent Input: "A woman laughs over repeated scraping."\par
\noindent Output: "A woman cries over repeated scraping."\par
\noindent Explanation: Both ``laughs'' and ``cries'' are plausible human vocal actions, but they represent clearly different sound actions.\par
\noindent  The caption remains coherent while introducing a meaningful semantic shift.\par
\noindent Example 2:\par
\noindent Input: "A woman speaks over repeated scraping"\par
\noindent Output: "A woman talks over repeated scraping."\par
\noindent Explanation: ``Speaks'' and ``talks'' describe nearly the same sound action. \par
\noindent Near-synonym substitutions do not create a meaningful Sound Event hallucination, so this kind of weak negative is not allowed.\par
\noindent ---\par
\noindent Input: \{\}\par
\noindent Output:\par
\noindent Only return the modified caption\par
\end{tcolorbox}
\caption{Prompt for perturbing exactly one sound event while preserving the remaining caption information.}
\label{fig:perturbation_sound_event}
\end{figure*}

\begin{figure*}[p]
\centering
\begin{tcolorbox}[colframe=black,colback=gray!10,arc=5mm,
title={Source Perturbation Prompt},fonttitle=\bfseries,
left=2mm,right=2mm,top=1mm,bottom=1mm,boxrule=0.5pt]
\footnotesize\raggedright
\setlength{\parindent}{0pt}\setlength{\parskip}{0pt}
\noindent \textbf{System\_prompt} :\par
\noindent You are a hallucination caption generator who can rewrite the caption into a\par
\noindent hallucinated caption that sounds plausible but is factually incorrect.\par
\noindent \textbf{User\_prompt} :\par
\noindent You are given an audio caption. Your task is to identify one noun\par
\noindent from the caption and replace it with a new noun. The new noun must meet the\par
\noindent following criteria: \par
\noindent 1. Modify exactly one Source in the caption.\par
\noindent 2. Preserve all other information, including:\par
\noindent - Sound Events: what sounds occur\par
\noindent - Acoustic Attributes: loudness, pitch, duration, distance, tone, etc.\par
\noindent - Temporal Relations: ordering, overlap, simultaneity, or other timing relationships between Sound Events\par
\noindent - Any other Sources not selected for modification\par
\noindent 3. The replacement Source must be semantically distinct from the original Source. Do not use a synonym, subtype, or closely related entity.\par
\noindent 4. The replacement Source must be able to plausibly produce the same Sound Event. Do not create a semantic or physical contradiction.\par
\noindent 5. Do not add, remove, or modify any Sound Event, Acoustic Attribute, or Temporal Relation.\par
\noindent 6. If no identifiable Source exists, or no plausible and sufficiently distinct replacement can be made while preserving the other information, return none.\par
\noindent Example 1:\par
\noindent Input: "A woman speaks over repeated scraping"\par
\noindent Output: "A man speaks over repeated scraping"\par
\noindent Explanation: Both "woman" and "man" can perform the action "speaks over repeated\par
\noindent scraping," so the caption still makes logical sense. Replacing "woman" with "man"\par
\noindent creates a meaningful semantic change in the context of the caption.\par
\noindent This is a good example (a positive case) because the substitution introduces semantic\par
\noindent contrast while maintaining contextual coherence.\par
\noindent Example 2:\par
\noindent Input: "A dog runs across the field."\par
\noindent Output: "A puppy runs across the field."\par
\noindent Explanation: "Dog" and "puppy" both refer to similar animals, with "puppy" being a\par
\noindent younger version of a "dog." Although the substitution makes sense in the caption,\par
\noindent the semantic difference between the two is relatively small.\par
\noindent This is a less effective example (a negative case) because the substituted noun is too\par
\noindent close in meaning to the original and does not produce a significant semantic shift.\par
\noindent Input: \{\}\par
\noindent Output:\par
\noindent Only return the modified caption\par
\end{tcolorbox}
\caption{Prompt for replacing exactly one sound source with a plausible, semantically distinct source.}
\label{fig:perturbation_source}
\end{figure*}

\begin{figure*}[p]
\centering
\begin{tcolorbox}[colframe=black,colback=gray!10,arc=5mm,
title={Acoustic Attribute Perturbation Prompt},fonttitle=\bfseries,
left=2mm,right=2mm,top=1mm,bottom=1mm,boxrule=0.5pt]
\footnotesize\raggedright
\setlength{\parindent}{0pt}\setlength{\parskip}{0pt}
\noindent \textbf{System\_prompt} :\par
\noindent You are a hallucination caption generator who can rewrite the caption into a\par
\noindent hallucinated caption that sounds plausible but is factually incorrect.\par
\noindent \textbf{User\_prompt} :\par
\noindent You are given an audio caption. Your task is to modify only one Acoustic Attribute associated with a Sound Event in the caption.\par
\noindent First, identify the Acoustic Attributes explicitly described in the caption. An Acoustic Attribute refers to an auditory characteristic of a Sound Event as perceived by humans, such as Volume, Pitch, Texture, Count, Tone, Timbre or other perceptual sound qualities.\par
\noindent Replace exactly one Acoustic Attribute with a different Acoustic Attribute.\par
\noindent 1. Preserve all information except the selected Acoustic Attribute, including:\par
\noindent - Sound Events: what sounds occur\par
\noindent - Sources: who or what produces each sound\par
\noindent - Temporal Relations: ordering, overlap, simultaneity, foreground/background, or other timing relationships between sound events\par
\noindent 2. The selected Acoustic Attribute may describe properties such as Volume, Pitch, Texture, Count, Tone.\par
\noindent 3. Replace exactly one Acoustic Attribute with a perceptually and semantically distinct value, preferably within the same attribute dimension (e.g., high-pitched \(\rightarrow\) low-pitched, faint \(\rightarrow\) loud, distant \(\rightarrow\) nearby).\par
\noindent 4. Do not add, remove, or replace any Sound Event or Source, and do not modify unrelated Acoustic Attributes.\par
\noindent 5. Avoid trivial or near-synonymous modifications that preserve nearly the same auditory meaning, such as loud \(\rightarrow\) very loud, quiet \(\rightarrow\) soft, or high-pitched \(\rightarrow\) shrill.\par
\noindent ---\par
\noindent Example 1:\par
\noindent Input: "A faint engine hums continuously in the distance."\par
\noindent Output: "A loud engine hums continuously in the distance."\par
\noindent Explanation: ``Faint'' and ``loud'' indicate clearly different volume levels. Only the Acoustic Attribute changes, creating a meaningful perceptual contrast.\par
\noindent Example 2:\par
\noindent Input: "A loud engine is running."\par
\noindent Output: "A powerful engine is running."\par
\noindent Explanation: ``Loud'' and ``powerful'' are too similar in auditory meaning. The change is plausible but not distinct enough.\par
\noindent ---\par
\noindent Input: \{\}\par
\noindent Output:\par
\noindent Only return the modified caption\par
\end{tcolorbox}
\caption{Prompt for perturbing exactly one acoustic attribute of an existing sound event.}
\label{fig:perturbation_acoustic_attribute}
\end{figure*}

\begin{figure*}[p]
\centering
\begin{tcolorbox}[colframe=black,colback=gray!10,arc=5mm,
title={Temporal Relation Perturbation Prompt},fonttitle=\bfseries,
left=2mm,right=2mm,top=1mm,bottom=1mm,boxrule=0.5pt]
\footnotesize\raggedright
\setlength{\parindent}{0pt}\setlength{\parskip}{0pt}
\noindent \textbf{System\_prompt} :\par
\noindent You are a hallucination caption generator who can rewrite the caption into a hallucinated caption that sounds plausible but is factually incorrect.\par
\noindent \textbf{User\_prompt} :\par
\noindent You are given an audio caption. Your task is to modify only the Temporal Relation between existing sound events in the caption.\par
\noindent First, identify the distinct Sound Events described in the caption.\par
\noindent If the caption contains fewer than two distinct Sound Events, return none.\par
\noindent If no explicit or inferable temporal relation exists between at least two Sound Events, return none.\par
\noindent Otherwise, generate a temporally hallucinated caption according to the following criteria:\par
\noindent 1. Preserve all non-temporal information in the original caption, including:\par
\noindent - Sound Events: what sounds occur\par
\noindent - Sources: who or what produces the sounds\par
\noindent - Acoustic Attributes: auditory characteristics such as loudness, pitch, continuity, or clarity\par
\noindent 2. Modify only the Temporal Relation between at least two existing sound events.\par
\noindent 3. The modified temporal relation must be factually different from the original caption. Possible perturbations include:\par
\noindent - reversing event order: A before B \(\rightarrow\) B before A\par
\noindent - changing before/after relations\par
\noindent - changing sequential events into simultaneous or overlapping events\par
\noindent - changing simultaneous or overlapping events into sequential events\par
\noindent ---\par
\noindent Example 1:\par
\noindent Input: "Men speaking then sneezing."\par
\noindent Output: "Men sneezing then speaking."\par
\noindent Explanation:\par
\noindent The sound events, sources, and other non-temporal information remain unchanged. Only the temporal order between speaking and sneezing is reversed.\par
\noindent This is a good example because the hallucination is caused exclusively by a Temporal Relation perturbation.\par
\noindent Example 2:\par
\noindent Input: "High pitched drilling followed by rustling."\par
\noindent Output: "High pitched drilling then rustling."\par
\noindent Explanation: "followed by" and "then" express essentially the same temporal order. The wording changes, but the Temporal Relation does not, so this is not a meaningful hallucination.\par
\noindent Example 3:\par
\noindent Input: "A dog barking loudly."\par
\noindent Output: "none"\par
\noindent Explanation:\par
\noindent Only one distinct Sound Event, barking, is present, so there is no Temporal Relation between multiple Sound Events to perturb.\par
\noindent ---\par
\noindent Input: \{\}\par
\noindent Output:\par
\vspace{2pt}
\noindent Only return the modified caption.\par
\end{tcolorbox}
\caption{Prompt for perturbing temporal relations between existing sound events.}
\label{fig:perturbation_temporal_relation}
\end{figure*}

\begin{figure*}[p]
\centering
\begin{tcolorbox}[colframe=black,colback=gray!10,arc=5mm,
title={Data Corruption Prompt},fonttitle=\bfseries,
left=2mm,right=2mm,top=1mm,bottom=1mm,boxrule=0.5pt]
\footnotesize\raggedright
\setlength{\parindent}{0pt}\setlength{\parskip}{0pt}
\noindent \textbf{System\_prompt} :\par
\noindent You are a helpful assistant who can rewrite the caption based on the examples and\par
\noindent requirements I have provided.\par
\noindent \textbf{User\_prompt} :\par
\noindent I will provide you an audio caption.\par
\noindent Follow the instruction below and perturb the input caption.\par
\noindent I will give you an example.\par
\noindent Instruction: \{\}\par
\noindent Input caption: \{\}\par
\noindent Only output the perturbed caption without instructions in English!!!\par
\noindent ---\par
\noindent \textbf{Incomplete Caption.} Rewrite the caption to make it incomplete by removing a\par
\noindent key element while preserving the rest of the caption as much as possible.\par
\noindent Example:\par
\noindent Input: The teacher explained the homework assignment clearly to the students.\par
\noindent Output: The teacher explained the homework assignment clearly to.\par
\noindent Input : The teacher explained the homework assignment clearly to the students.\par
\noindent Output : The teacher explained the.\par
\noindent \textbf{Repeated Event.} Rewrite the caption to introduce unnecessary repetition of an\par
\noindent event, making it sound redundant.\par
\noindent Example:\par
\noindent Input: The children started singing loudly.\par
\noindent Output: The children started singing, and then they sang loudly again.\par
\noindent \textbf{Repeated Adverb.} Rewrite the caption to add unnecessary repetition of an adverb,\par
\noindent making it sound redundant.\par
\noindent Example:\par
\noindent Input: She walked slowly down the hall.\par
\noindent Output: She walked slowly, very slowly down the hall.\par
\noindent \textbf{Missing Conjunction.} Rewrite the caption by omitting a necessary conjunction, so\par
\noindent the caption sounds slightly disconnected or incomplete.\par
\noindent Example:\par
\noindent Input: The car started moving, and the engine roared.\par
\noindent Output: The car started moving, the engine roared.\par
\noindent \textbf{Missing Verb.} Rewrite the caption by removing a main verb, making the caption\par
\noindent feel like it lacks an action or event.\par
\noindent Example:\par
\noindent Input: The chef prepared the meal with great care.\par
\noindent Output: The chef the meal with great care.\par
\noindent \textbf{Rewrite the Caption in Less Than Five Words.} Rewrite the caption to condense\par
\noindent it to five words or fewer while preserving its main idea as much as possible.\par
\noindent Example:\par
\noindent Input: The artist painted a beautiful landscape on a large canvas.\par
\noindent Output: The artist painted beautifully.\par
\end{tcolorbox}
\caption{Shared data-corruption prompt with all six instructions and their examples. The first \texttt{\{\}} is replaced with the selected instruction, and the second with the input caption; all examples remain in the user message.}
\label{fig:perturbation_data_corruption}
\end{figure*}

\FloatBarrier
\clearpage

\subsection{Training Data Format}
\label{sec:appendix_training}
We construct instruction--target pairs from teacher-generated assessments to support both score-only and score-with-rationale outputs.
The requested scope covers all five dimensions (Overall and the four semantic components), a single component, or Overall alone.
Table~\ref{tab:training_output_formats} reports the observed distribution in the training split; the percentages describe example counts rather than token counts or configured sampling probabilities.

\begin{table}[!ht]
\centering
\caption{Output-format distribution among the 104,401 training examples. Shares are computed from example counts and rounded independently to two decimal places.}
\label{tab:training_output_formats}
\small
\setlength{\tabcolsep}{4pt}
\renewcommand{\arraystretch}{1.08}
\begin{tabularx}{\linewidth}{lc>{\raggedright\arraybackslash}Xrr}
\toprule
Output scope & \shortstack{Overall\\position} & Output fields and order & Examples & Share (\%) \\
\midrule
All five dimensions & First & Score $\rightarrow$ rationale & 26,083 & 24.98 \\
All five dimensions & Last & Score $\rightarrow$ rationale & 26,032 & 24.93 \\
All five dimensions & Last & Rationale $\rightarrow$ score & 19,956 & 19.11 \\
All five dimensions & First & Rationale $\rightarrow$ score & 15,604 & 14.95 \\
All five dimensions & First & Score only & 4,195 & 4.02 \\
All five dimensions & Last & Score only & 4,145 & 3.97 \\
\midrule
Single component & -- & Rationale $\rightarrow$ score & 4,263 & 4.08 \\
\midrule
Overall only & -- & Score $\rightarrow$ rationale & 1,568 & 1.50 \\
Overall only & -- & Score only & 1,527 & 1.46 \\
Overall only & -- & Rationale $\rightarrow$ score & 1,028 & 0.98 \\
\midrule
\multicolumn{3}{l}{Total} & 104,401 & 100.00 \\
\bottomrule
\end{tabularx}
\end{table}

\FloatBarrier

\paragraph{Output ordering.}
For full-axis outputs, Overall is placed either first or last, while the four component axes follow either a fixed or a shuffled order.
This allows instructions to place the component relevant to a given perturbation earlier in the output while retaining the chosen Overall position.
Targets containing both scores and rationales also vary their field order, as shown in Table~\ref{tab:training_output_formats}.

\paragraph{Representative training example.}
Figure~\ref{fig:training_data_format} illustrates the full-axis, overall-first, score-before-rationale format, which accounts for 24.98\% of training examples.
The instruction specifies the requested scope and ordering, and the assistant target follows that format.
Teacher scores are normalized to $[0,1]$ by dividing by 100; synthetic references are excluded from the student input.

\begin{figure*}[!htbp]
\centering
\begin{tcolorbox}[colframe=black,colback=gray!10,arc=5mm,
title={Training Data Format},fonttitle=\bfseries,left=2mm,right=2mm,top=1mm,bottom=1mm,boxrule=0.5pt]
\fontsize{8}{9}\selectfont\raggedright\setlength{\parindent}{0pt}\setlength{\parskip}{0pt}
\textbf{User message}\par
\texttt{\textless audio\textgreater}\par
\noindent Instruction: Judge the candidate caption based on audio-caption quality criteria and assign scores.\par
\vspace{2pt}
\noindent \textbf{Evaluation axes:}\par
\noindent - overall: holistic caption quality based on all relevant matches, omissions, and hallucinations.\par
\noindent - sound\_event: what sound events occur, such as sirens, speech, footsteps, honking, or barking.\par
\noindent - source: who or what produces the sound, such as an ambulance, man, woman, vehicle, or dog.\par
\noindent - acoustic\_attribute: auditory characteristics of sound and how it is perceived by humans, such as loud, high-pitched, continuous, playful, or clear.\par
\noindent - temporal\_relation: timing and relationships between sound events, such as before, after, during, simultaneous, overlapping, background, and foreground.\par
\vspace{2pt}
\noindent Use normalized scores from 0.00 to 1.00 with exactly two decimal places.\par
\noindent 0.00 means the caption does not describe the audio at all.\par
\noindent 1.00 means the caption accurately and clearly describes the audio.\par
\vspace{2pt}
\noindent Return strict JSON only.\par
\noindent Include exactly these top-level keys in this order: overall, sound\_event, source, acoustic\_attribute, temporal\_relation.\par
\noindent For every object, write "score" before "reason".\par
\noindent Do not include any extra keys.\par
\vspace{2pt}
\noindent \textbf{Return exactly this JSON schema:}\par
\begin{verbatim}
{
  "overall": {"score": 0.00, "reason": "..."},
  "sound_event": {"score": 0.00, "reason": "..."},
  "source": {"score": 0.00, "reason": "..."},
  "acoustic_attribute": {"score": 0.00, "reason": "..."},
  "temporal_relation": {"score": 0.00, "reason": "..."}
}
\end{verbatim}
\vspace{2pt}
\noindent Candidate caption: The audio consists of a dog barking three times in rapid succession. The barks are sharp, clear, and relatively high-pitched, characteristic of a medium-sized dog. There is no other background noise, making the barking sound very distinct and isolated.\par
\smallskip\hrule\smallskip
\textbf{Assistant target}\par
{\ttfamily\fontsize{8}{9}\selectfont
\noindent\{\par
{\leftskip=1em\relax\noindent
"overall": \{"score": 0.96, "reason": "\textrm{...}"\},\par}
{\leftskip=1em\relax\noindent
"sound\_event": \{"score": 1.00, "reason": "\textrm{...}"\},\par}
{\leftskip=1em\relax\noindent
"source": \{"score": 0.90, "reason": "\textrm{...}"\},\par}
{\leftskip=1em\relax\noindent
"acoustic\_attribute": \{"score": 0.95, "reason": "\textrm{...}"\},\par}
{\leftskip=1em\relax\noindent
"temporal\_relation": \{"score": 1.00, "reason": "\textrm{...}"\}\par}
\noindent\}\par
}
\end{tcolorbox}
\caption{Training example with the full user instruction and assistant target.}
\label{fig:training_data_format}
\end{figure*}

\clearpage

\section{Benchmark Evaluation Prompts}
\label{sec:appendix_benchmark_prompts}

\subsection{Evaluation Settings}
\label{sec:appendix_evaluation_settings}
We set Gemini-3-Flash and Gemini-3.1-Pro thinking levels to minimal and low, respectively. For open-weight LALMs, FLEUR smoothing uses the probability $p(i,j)$ of digit $i\in\{0,\ldots,9\}$ at decimal position $j$:
\[
S_{\mathrm{FLEUR}}=\sum_{j=1}^{2}10^{-j}\sum_{i=0}^{9}i\,p(i,j).
\]
BRACE-Main contains 1,145 pairs from 275 AudioCaps clips and 1,351 pairs from 300 Clotho clips. Reference-based metrics compare candidate captions with human references; these are not directly applicable to RELATE/PAM text-to-audio evaluation, where the generated audio itself is the target. We use PAM's relevance (REL) ratings rather than its overall-quality (OVL) ratings.
Training supervision includes all five dimensions with scores and rationales (83.98\%), scores only (7.99\%), a single semantic component (4.08\%), or Overall only (3.95\%).

\subsection{Default Evaluation Templates}
Figures~\ref{fig:fleur_evaluation} and~\ref{fig:judge_evaluation} show fixed, reference-free templates used across BRACE~\citep{guo2025brace}, RELATE~\citep{kanamori25_interspeech}, and PAM~\citep{deshmukh2024pam}.
Baselines use an audio-adapted FLEUR prompt~\citep{lee2024fleur}; our default judge template requests all five dimensions with Overall first and score before rationale. FLEUR smoothing uses digit-token probabilities separately from the generated score; Gemini results use raw scores because these probabilities were unavailable.

\begin{figure*}[!htbp]
\centering
\begin{tcolorbox}[colframe=black,colback=gray!10,arc=5mm,
title={FLEUR Evaluation Prompt},fonttitle=\bfseries,left=2mm,right=2mm,top=1mm,bottom=1mm,boxrule=0.5pt]
\footnotesize\raggedright\setlength{\parindent}{0pt}\setlength{\parskip}{0pt}
\noindent Your task is to evaluate and rate the caption on a scale of 0.0 to 1.0 based on the given Grading Criteria. (Print Real Number Score ONLY)\par
\vspace{3pt}
\noindent \textbf{Grading Criteria:}\par
\vspace{3pt}
\noindent 0.0: The caption does not describe the audio at all.\par
\noindent 1.0: The caption accurately and clearly describes the audio.\par
\vspace{3pt}
\noindent Caption: \{pred\_caption\}\par
\vspace{3pt}
\noindent \textbf{Score(Choose a rating from 0.0 to 1.0):}\par
\end{tcolorbox}
\caption{FLEUR evaluation prompt with the original one-decimal score scale.}
\label{fig:fleur_evaluation}
\end{figure*}

\begin{figure*}[!htbp]
\centering
\begin{tcolorbox}[colframe=black,colback=gray!10,arc=5mm,
title={\model Evaluation Prompt},fonttitle=\bfseries,left=2mm,right=2mm,top=1mm,bottom=1mm,boxrule=0.5pt]
\footnotesize\raggedright\setlength{\parindent}{0pt}\setlength{\parskip}{0pt}
\noindent Instruction: Judge the candidate caption based on audio-caption quality criteria and assign scores.\par
\vspace{3pt}
\noindent \textbf{Evaluation axes:}\par
\noindent - overall: holistic caption quality based on all relevant matches, omissions, and hallucinations.\par
\noindent - sound\_event: what sound events occur, such as sirens, speech, footsteps, honking, or barking.\par
\noindent - source: who or what produces the sound, such as an ambulance, man, woman, vehicle, or dog.\par
\noindent - acoustic\_attribute: auditory characteristics of sound and how it is perceived by humans, such as loud, high-pitched, continuous, playful, or clear.\par
\noindent - temporal\_relation: timing and relationships between sound events, such as before, after, during, simultaneous, overlapping, background, and foreground.\par
\vspace{3pt}
\noindent Use normalized scores from 0.00 to 1.00 with exactly two decimal places.\par
\noindent 0.00 means the caption does not describe the audio at all.\par
\noindent 1.00 means the caption accurately and clearly describes the audio.\par
\vspace{3pt}
\noindent Return strict JSON only.\par
\noindent Include exactly these top-level keys in this order: overall, sound\_event, source, acoustic\_attribute, temporal\_relation.\par
\noindent For every object, write "score" before "reason".\par
\noindent Do not include any extra keys.\par
\vspace{3pt}
\noindent \textbf{Return exactly this JSON schema:}\par
\begin{verbatim}
{
  "overall": {"score": 0.00, "reason": "..."},
  "sound_event": {"score": 0.00, "reason": "..."},
  "source": {"score": 0.00, "reason": "..."},
  "acoustic_attribute": {"score": 0.00, "reason": "..."},
  "temporal_relation": {"score": 0.00, "reason": "..."}
}
\end{verbatim}
\vspace{3pt}
\noindent Candidate caption: \{pred\_caption\}\par
\end{tcolorbox}
\caption{Fixed evaluation template for \model, identical to the training instruction in Figure~\ref{fig:training_data_format}.}
\label{fig:judge_evaluation}
\end{figure*}

\FloatBarrier
\clearpage

\subsection{Output Scope and Ordering Variants}
Figure~\ref{fig:judge_score_only} gives the score-only counterpart of the default judge template.
Figures~\ref{fig:judge_relevant_axis_score_only} and~\ref{fig:judge_relevant_axis_score_reason} show relevant-axis variants with scores only and scores plus rationales, respectively.
In these variants, Overall remains first and the component corresponding to the evaluation criterion is placed second; the remaining components retain their relative order. We use Temporal Relation as the example. The relevant axis is specified from the evaluation criterion rather than inferred by the judge, and all five dimensions remain in the output.

Sound Event is already second in the default order, so its position is unchanged in the relevant-axis templates.
The single-axis template requests only one selected axis, with its score followed by a rationale; each axis is evaluated in a separate request. Figure~\ref{fig:judge_single_axis_score_reason} illustrates this format with Temporal Relation.

\begin{figure*}[!htbp]
\centering
\begin{tcolorbox}[colframe=black,colback=gray!10,arc=5mm,
title={Audio-Compass Evaluation Prompt (Score Only)},fonttitle=\bfseries,left=2mm,right=2mm,top=1mm,bottom=1mm,boxrule=0.5pt]
\footnotesize\raggedright\setlength{\parindent}{0pt}\setlength{\parskip}{0pt}
\noindent Instruction: Judge the candidate caption based on audio-caption quality criteria and assign scores.\par
\vspace{3pt}
\noindent \textbf{Evaluation axes:}\par
\noindent - overall: holistic caption quality based on all relevant matches, omissions, and hallucinations.\par
\noindent - sound\_event: what sound events occur, such as sirens, speech, footsteps, honking, or barking.\par
\noindent - source: who or what produces the sound, such as an ambulance, man, woman, vehicle, or dog.\par
\noindent - acoustic\_attribute: auditory characteristics of sound and how it is perceived by humans, such as loud, high-pitched, continuous, playful, or clear.\par
\noindent - temporal\_relation: timing and relationships between sound events, such as before, after, during, simultaneous, overlapping, background, and foreground.\par
\vspace{3pt}
\noindent Use normalized scores from 0.00 to 1.00 with exactly two decimal places.\par
\noindent 0.00 means the caption does not describe the audio at all.\par
\noindent 1.00 means the caption accurately and clearly describes the audio.\par
\vspace{3pt}
\noindent Return strict JSON only.\par
\noindent Include exactly these top-level keys in this order: overall, sound\_event, source, acoustic\_attribute, temporal\_relation.\par
\noindent Return scores only. Do not include reasons.\par
\noindent Do not include any extra keys.\par
\vspace{3pt}
\noindent \textbf{Return exactly this JSON schema:}\par
\begin{verbatim}
{
  "overall": 0.00,
  "sound_event": 0.00,
  "source": 0.00,
  "acoustic_attribute": 0.00,
  "temporal_relation": 0.00
}
\end{verbatim}
\vspace{3pt}
\noindent Candidate caption: \{pred\_caption\}\par
\end{tcolorbox}
\caption{Score-only evaluation template with Overall first and the four components in the default order.}
\label{fig:judge_score_only}
\end{figure*}

\clearpage
\begin{figure*}[!htbp]
\centering
\begin{tcolorbox}[colframe=black,colback=gray!10,arc=5mm,
title={Audio-Compass Evaluation Prompt (Relevant Axis Second, Score Only)},fonttitle=\bfseries,left=2mm,right=2mm,top=1mm,bottom=1mm,boxrule=0.5pt]
\footnotesize\raggedright\setlength{\parindent}{0pt}\setlength{\parskip}{0pt}
\noindent Instruction: Judge the candidate caption based on audio-caption quality criteria and assign scores.\par
\vspace{3pt}
\noindent \textbf{Evaluation axes:}\par
\noindent - overall: holistic caption quality based on all relevant matches, omissions, and hallucinations.\par
\noindent - temporal\_relation: timing and relationships between sound events, such as before, after, during, simultaneous, overlapping, background, and foreground.\par
\noindent - sound\_event: what sound events occur, such as sirens, speech, footsteps, honking, or barking.\par
\noindent - source: who or what produces the sound, such as an ambulance, man, woman, vehicle, or dog.\par
\noindent - acoustic\_attribute: auditory characteristics of sound and how it is perceived by humans, such as loud, high-pitched, continuous, playful, or clear.\par
\vspace{3pt}
\noindent Use normalized scores from 0.00 to 1.00 with exactly two decimal places.\par
\noindent 0.00 means the caption does not describe the audio at all.\par
\noindent 1.00 means the caption accurately and clearly describes the audio.\par
\vspace{3pt}
\noindent Return strict JSON only.\par
\noindent Include exactly these top-level keys in this order: overall, temporal\_relation, sound\_event, source, acoustic\_attribute.\par
\noindent Return scores only. Do not include reasons.\par
\noindent Do not include any extra keys.\par
\vspace{3pt}
\noindent \textbf{Return exactly this JSON schema:}\par
\begin{verbatim}
{
  "overall": 0.00,
  "temporal_relation": 0.00,
  "sound_event": 0.00,
  "source": 0.00,
  "acoustic_attribute": 0.00
}
\end{verbatim}
\vspace{3pt}
\noindent Candidate caption: \{pred\_caption\}\par
\end{tcolorbox}
\caption{Relevant-axis score-only evaluation template, illustrated with Temporal Relation immediately after Overall. All five scores are retained.}
\label{fig:judge_relevant_axis_score_only}
\end{figure*}

\clearpage
\begin{figure*}[!htbp]
\centering
\begin{tcolorbox}[colframe=black,colback=gray!10,arc=5mm,
title={Audio-Compass Evaluation Prompt (Relevant Axis Second, Score + Rationale)},fonttitle=\bfseries,left=2mm,right=2mm,top=1mm,bottom=1mm,boxrule=0.5pt]
\footnotesize\raggedright\setlength{\parindent}{0pt}\setlength{\parskip}{0pt}
\noindent Instruction: Judge the candidate caption based on audio-caption quality criteria and assign scores.\par
\vspace{3pt}
\noindent \textbf{Evaluation axes:}\par
\noindent - overall: holistic caption quality based on all relevant matches, omissions, and hallucinations.\par
\noindent - temporal\_relation: timing and relationships between sound events, such as before, after, during, simultaneous, overlapping, background, and foreground.\par
\noindent - sound\_event: what sound events occur, such as sirens, speech, footsteps, honking, or barking.\par
\noindent - source: who or what produces the sound, such as an ambulance, man, woman, vehicle, or dog.\par
\noindent - acoustic\_attribute: auditory characteristics of sound and how it is perceived by humans, such as loud, high-pitched, continuous, playful, or clear.\par
\vspace{3pt}
\noindent Use normalized scores from 0.00 to 1.00 with exactly two decimal places.\par
\noindent 0.00 means the caption does not describe the audio at all.\par
\noindent 1.00 means the caption accurately and clearly describes the audio.\par
\vspace{3pt}
\noindent Return strict JSON only.\par
\noindent Include exactly these top-level keys in this order: overall, temporal\_relation, sound\_event, source, acoustic\_attribute.\par
\noindent For every object, write "score" before "reason".\par
\noindent Do not include any extra keys.\par
\vspace{3pt}
\noindent \textbf{Return exactly this JSON schema:}\par
\begin{verbatim}
{
  "overall": {"score": 0.00, "reason": "..."},
  "temporal_relation": {"score": 0.00, "reason": "..."},
  "sound_event": {"score": 0.00, "reason": "..."},
  "source": {"score": 0.00, "reason": "..."},
  "acoustic_attribute": {"score": 0.00, "reason": "..."}
}
\end{verbatim}
\vspace{3pt}
\noindent Candidate caption: \{pred\_caption\}\par
\end{tcolorbox}
\caption{Relevant-axis score-with-rationale evaluation template, illustrated with Temporal Relation immediately after Overall. Each of the five outputs contains a score followed by a rationale.}
\label{fig:judge_relevant_axis_score_reason}
\end{figure*}

\FloatBarrier
\clearpage
\begin{figure*}[!htbp]
\centering
\begin{tcolorbox}[colframe=black,colback=gray!10,arc=5mm,
title={Audio-Compass Evaluation Prompt (Single Axis, Score + Rationale)},fonttitle=\bfseries,left=2mm,right=2mm,top=1mm,bottom=1mm,boxrule=0.5pt]
\footnotesize\raggedright\setlength{\parindent}{0pt}\setlength{\parskip}{0pt}
\noindent Instruction: Judge the candidate caption based on audio-caption quality criteria and assign scores.\par
\vspace{3pt}
\noindent \textbf{Evaluation axes:}\par
\noindent - temporal\_relation: timing and relationships between sound events, such as before, after, during, simultaneous, overlapping, background, and foreground.\par
\vspace{3pt}
\noindent Use normalized scores from 0.00 to 1.00 with exactly two decimal places.\par
\noindent 0.00 means the caption does not describe the audio at all.\par
\noindent 1.00 means the caption accurately and clearly describes the audio.\par
\vspace{3pt}
\noindent Return strict JSON only.\par
\noindent Evaluate only the temporal\_relation axis.\par
\noindent Return only the temporal\_relation object.\par
\noindent For every object, write "score" before "reason".\par
\noindent Do not include overall or any other axis.\par
\vspace{3pt}
\noindent \textbf{Return exactly this JSON schema:}\par
\begin{verbatim}
{
  "temporal_relation": {
    "score": 0.00,
    "reason": "..."
  }
}
\end{verbatim}
\vspace{3pt}
\noindent Candidate caption: \{pred\_caption\}\par
\end{tcolorbox}
\caption{Single-axis score-with-rationale evaluation template, illustrated with Temporal Relation. Only the requested axis is returned, with its score followed by a rationale.}
\label{fig:judge_single_axis_score_reason}
\end{figure*}

\FloatBarrier

\end{document}